\documentclass{amsart}

\usepackage[T1]{fontenc}
\usepackage[utf8]{inputenc}

\usepackage{amsmath,amssymb,amsfonts,amsthm,amsopn,amscd,mathtools,mathrsfs,bm,dsfont,bbm,esint,bigints}
\usepackage{scalerel,stackengine,relsize}
\stackMath

\allowdisplaybreaks
\usepackage{graphicx}
\usepackage{tikz}
\usepackage{tikz-3dplot}

\usetikzlibrary{positioning,arrows.meta,fadings}

\usepackage{enumitem}
\usepackage{array}
\usepackage{booktabs}
\usepackage{multirow}
\usepackage{caption}
\usepackage{subcaption}
\usepackage{algorithm}
\usepackage{algorithmic}
\usepackage{listings}
\usepackage{verbatim}
\usepackage{ifthen}
\usepackage{etoolbox}
\usepackage{musicography}

\usepackage[
backend=bibtex,
style=numeric,
sorting=none,
bibencoding=utf8,
language=auto,
autolang=other,
maxnames=10
]{biblatex}

\usepackage{hyperref}

\hypersetup{
    colorlinks=false,
    citebordercolor={0 1 0},
    pdfborder={0 0 1}
}
\theoremstyle{plain}

\newtheorem{theorem}{Theorem}
\newtheorem{proposition}{Proposition}
\newtheorem{lemma}{Lemma}
\newtheorem{corollary}{Corollary}

\theoremstyle{definition}

\newtheorem{definition}{Definition}

\theoremstyle{remark}

\newcommand{\F}{\mathbb{F}}
\newcommand{\Z}{\mathbb{Z}}
\newcommand{\N}{\mathbb{N}}
\newcommand{\R}{\mathbf{R}}
\newcommand{\K}{\mathbf{K}}
\newcommand{\E}{\mathbf{E}}
\newcommand{\OO}{\mathcal{O}}
\newcommand{\LL}{\mathbb{L}} 
\newcommand{\Q}{\mathbb{Q}}
\newcommand{\RR}{\mathbb{R}}

\newcommand{\SA}{\mathscr{A}}
\newcommand{\SAql}{{\mathscr{A}_{ql}}}

\newcommand{\Norm}{\operatorname{N}}
\newcommand{\supp}{\operatorname{supp}}
\newcommand{\GL}{\operatorname{GL}}

\newcommand{\id}{\mathbf{1}}
\newcommand{\norm}[1]{\left\lVert #1\right\rVert}

\renewcommand{\r}{\mathbb{R}}
\renewcommand{\c}{\mathbb{C}}

\newcommand{\eps}{\varepsilon}

\renewcommand{\le}{\leqslant}
\renewcommand{\leq}{\leqslant}
\renewcommand{\ge}{\geqslant}
\renewcommand{\geq}{\geqslant}
\renewcommand{\setminus}{\smallsetminus}

\DeclareMathOperator{\im}{Im}
\DeclareMathOperator{\dist}{dist}

\DeclareMathOperator{\Tr}{Tr}

\newcommand\reallywidehat[1]{
\savestack{\tmpbox}{
\stretchto{
\scaleto{
\scalerel*[\widthof{\ensuremath{#1}}]
{\kern-.6pt\bigwedge\kern-.6pt}
{\rule[-\textheight/2]{1ex}{\textheight}}
}{\textheight}
}{0.5ex}
}
\stackon[1pt]{#1}{\tmpbox}
}

\title{Quantum many-body cat maps and the Second Law of Thermodynamics}

\author{Ania Freymond}
\address{University of Southern California}
\author{Anton Kapustin}
\address{California Institute of Technology\\
Institut des Hautes \'{E}tudes Scientifiques}

\begin{document}

\begin{abstract}
We study the Floquet dynamics generated by  translationally invariant  Clifford Quantum Cellular Automata acting on a system of qudits of dimension $Q$ on a $d$-dimensional cubic lattice. The resulting quantum dynamical systems can be viewed as quantizations of  infinite-dimensional versions of Arnold's cat map, with the Planck constant $\hbar=2\pi/Q$. We prove that if the dynamics is aperiodic, then the size of support of any nonidentity Pauli monomial grows at least logarithmically with time. This implies that for a large class of initial states, including all KMS states of all sufficiently uniform and sufficiently local Hamiltonians, the evolved state weakly converges to the infinite-temperature state at long times. Our results also imply that all aperiodic invertible abelian classical Cellular Automata with a finite alphabet are strongly diffusive. 
\end{abstract}

\maketitle

\newpage

\tableofcontents

\newpage

\section{Introduction}

There is a well-known tension between the invertibility of microscopic dynamics in closed Hamiltonian systems and the effectively irreversible observed behavior of macroscopic objects, even when their interaction with the environment is reduced to a minimum. This tension is only partially resolved by the special properties of the initial state. For example, the evolution of a large but finite isolated system of qubits is quasiperiodic regardless of the choice of the Hamiltonian or the initial state, thus approach to equilibrium, strictly speaking, can be expected only on a sufficiently short time scale. For integrable systems, equilibration does not happen at all. The crux of the problem is to explain why systems which do equilibrate at all reasonable time scales are so ubiquitous, and what sort of initial states the Second Law of Thermodynamics applies to.

In this paper we study these questions in the context of unitary Floquet dynamics of an infinite system of qubits. Unitary Floquet dynamics is invertible but need  not preserve energy, so approach to equilibrium means approach to a state of maximal entropy, i.e. the infinite-temperature state. Working with an infinite system of qubits is convenient because it side-steps the issue of time scales: for an infinite system, we expect that the Second Law applies strictly, not just at sufficiently short time scales. Thus, it evades the issue of recurrence.

In more detail, we study a system of qubits on $\Z^d\subset\mathbb{R}^d$ with a discrete-time evolution generated by a $*$-automorphism $\alpha:\SA\to\SA$ of the algebra of local observables $\SA$. We require this automorphism to preserve locality in the sense that if $a$ is an observable supported on a site $j\in\Z^d$, then $\alpha(a)$ is an observable supported on a ball of radius $r$ centered at $j$, where $r\geq 0$ can be chosen the same for all $j$. Such a $*$-automorphism is called a Quantum Cellular Automaton (QCA). For simplicity, we will also assume that $\alpha$ commutes with spatial translations. We would like to prove that for sufficiently ``chaotic'' $\alpha$ and a sufficiently nice initial state $\langle\ldots\rangle$, one has
$$
\lim_{n\to\infty}\langle \alpha^n(a)\rangle= \langle a\rangle_\infty
$$
for all $a\in\SA$. Here $\langle\ldots\rangle_\infty$ is the infinite-temperature state. If this property holds, we will say that $\alpha$ thermalizes the initial state $\langle\ldots\rangle$.

This problem has been studied in \cite{CQCA2} under a further simplifying assumption that $\alpha$ is a \emph{Clifford} QCA, i.e. maps a Pauli matrix to a product of Pauli matrices (Pauli monomial). Ref.\cite{CQCA2} identified a class of ``fractal'' QCAs, namely QCAs which do not exhibit any periodicity in time and space. We will  call them \emph{aperiodic}. In the case of Clifford QCAs, aperiodicity is easy to check. Using the results of \cite{HRT2020}, Ref. \cite{kapustin2026chaosthermalization} showed that any aperiodic Clifford QCA causes unbounded operator spreading for almost all times. That is, the support size of any nonscalar local operator is unbounded as a function of time and, if one excludes a vanishingly small fraction of times, diverges as time goes to infinity.\footnote{It was claimed in Ref. \cite{CQCA2} that the operator support is a divergent function of time, but as discussed in \cite{kapustin2026chaosthermalization} the  argument is not correct as it stands.} They also showed that any aperiodic Clifford QCA thermalizes a large class of initial states for almost all times. This class includes all Short-Range Entangled States which are not too far from the infinite-temperature state in the norm distance, as well as pure product states which are generic in a suitable sense, see \cite{kapustin2026chaosthermalization} for details. This property of aperiodic Clifford QCAs is substantially stronger than mixing with respect to the state $\langle\ldots\rangle_\infty$.

In this paper we substantially strengthen the results of Ref.\cite{kapustin2026chaosthermalization}. First, we show that an aperiodic Clifford QCA causes operator spreading for \emph{all times,} not just almost all times. This closes the loophole in the arguments of Ref. \cite{CQCA2} pointed out in \cite{kapustin2026chaosthermalization}. More precisely, we show that for every non-identity Pauli matrix or Pauli monomial $P$, the support size of the Pauli monomial $\alpha^n(P)$ diverges as $n\to\infty$. In fact, we show that it grows at least logarithmically with $n$, with the coefficient that depends only on $\alpha$. Second, we prove that aperiodic Clifford QCAs thermalize a much larger class of initial states than that considered in \cite{kapustin2026chaosthermalization}. This class includes all Gibbs (more precisely, KMS) states of not necessarily translationally-invariant Hamiltonians as well as all states whose preparation is affected by uniform spatially-uncorrelated depolarizing noise, no matter how small. In a sense, this shows that qubit systems subjected to aperiodic Clifford-Floquet dynamics obey the Second Law of Thermodynamics. 

We formulate our results for systems of qudits of arbitrary dimension $Q\geq 2$. Clifford QCAs generalize naturally to this setting, and all our results apply regardless of the value of $Q$. In the limit $Q\to\infty$, each qudit becomes a classical symplectic torus, and a Clifford QCA becomes a many-body version of Arnold's cat map \cite{Arnold}. Conversely, Clifford QCAs can be regarded as a quantization of many-body cat maps. Thermalization properties of classical many-body cat maps have recently been discussed in \cite{kapustin2026thermalizationmanybodyclassicalfloquet}. Below we will compare and contrast classical and quantum many-body cat maps. 

The content of the paper is as follows. In Section 2 we define the problem more precisely and define aperiodic and strongly diffusive translationally-invariant Clifford QCAs. In Section 3 we show that aperiodicity implies strong diffusivity (the converse is obvious). In Section 4 we quantify operator-spreading and show that for aperiodic Clifford QCAs it is at least logarithmic with time. In Section 5 we use these results to show that aperiodic Clifford QCAs thermalize a large class of initial states. Section 6 contains some additional remarks, including the implication of our results for classical Cellular Automata. 

\section{Mathematical setup}

We consider an infinite system of qudits of dimension $Q$, where $Q\geq2$ is an integer, arranged on the hypercubic lattice $\Z^d\subset\r^d$ with $N\geq1$ qudits at each site, the case $Q=2$ being that of qubits. A finite region $\Gamma\Subset\Z^d$ therefore has Hilbert space $\mathcal{H}_\Gamma=\bigotimes_{j\in\Gamma}(\c^Q)^{\otimes N}.$ Measurements confined to $\Gamma$ are represented by self-adjoint operators on $\mathcal{H}_\Gamma$. To include their products and complex linear combinations, we work with the full algebra of linear operators $\mathscr{A}_\Gamma=\operatorname{End}(\mathcal{H}_\Gamma)$. When $\Gamma\subseteq\Lambda$, the same operator is represented on the larger region by $a\mapsto a\otimes\id_{\Lambda\setminus\Gamma}$, with the identity acting on the additional sites. This identifies $\mathscr{A}_\Gamma$ with a subalgebra of $\mathscr{A}_\Lambda$, allowing us to assemble all local operators into the \textit{algebra of local observables}
\begin{align*}
\mathscr{A}=\bigcup_{\Gamma\Subset\Z^d}\mathscr{A}_\Gamma.
\end{align*}
The sites on which $a\in\mathscr{A}$ acts nontrivially form its \emph{support}, $\supp(a)$, equivalently the smallest finite region $\Gamma$ for which $a\in\mathscr{A}_\Gamma$. $\Gamma$ is unique because $\SA_\Gamma\cap\SA_{\Gamma'}=\SA_{\Gamma\cap\Gamma'}$.  Observables with disjoint supports commute because they act on different tensor factors.

The norm completion of $\SA$ is $\SAql$, the \emph{quasilocal algebra}. It will be needed only in Section \ref{sectionKMS} to describe Hamiltonian dynamics, under which a local observable generally develops tails extending beyond every finite region.

To specify a state, we assign expectation values to these local operators. On each finite region $\Gamma$, this is done using a positive density matrix $\rho_\Gamma$ of trace one, giving $\omega(a)=\Tr(\rho_\Gamma a),\, a\in\mathscr{A}_\Gamma$. The expectation of an observable must be independent of the region used to represent it, so the density matrices must agree under partial trace $\rho_\Gamma=\text{Tr}_{\Lambda\setminus\Gamma}\rho_\Lambda, \, \Gamma\subseteq\Lambda$. A compatible family therefore defines a single complex linear functional $\omega:\mathscr{A}\to\c$. Normalization and positivity of the density matrices mean that  $\omega(1)=1,\, \omega(a^*a)\geq0$ for all $a\in\mathscr{A}$
where $a^*$ denotes the adjoint. Conversely, every linear functional satisfying these conditions determines a unique compatible family of density matrices, so either description defines a state of the infinite system \cite{bratteli1997}. This formulation includes both pure and mixed states and requires no density matrix for the entire lattice.

The infinite-temperature state is obtained by taking every finite subsystem to be maximally mixed. To see this, consider the Gibbs density matrix of a finite system with Hamiltonian $H$ at temperature $T$,
\begin{align}\label{GibbsDensityMatrix}
\rho_\beta=\frac{e^{-\beta H}}{\text{Tr}(e^{-\beta H})}, \qquad \beta=\frac{1}{k_B T},
\end{align}
where $k_B$ is the Boltzmann constant and $\beta$ is the inverse temperature. As $T\to\infty$, we have $\beta\to0$ and all Boltzmann weights become equal, so the corresponding density matrices on our lattice are
\begin{align*}
\rho_{\Gamma,\infty}=\frac{1_\Gamma}{\dim\mathcal{H}_\Gamma}=Q^{-N|\Gamma|}1_\Gamma,
\end{align*}
which satisfy the compatibility condition and thus define the infinite-temperature state $\omega_\infty$ by $\omega_\infty(a)=Q^{-N|\Gamma|}\text{Tr}_{\mathcal{H}_\Gamma}(a),\, a\in\mathscr{A}_\Gamma.$ Cyclicity of the matrix trace makes this a \emph{tracial state}, so $\omega_\infty(ab)=\omega_\infty(ba),\, a,b\in\mathscr{A}$.

For an infinite system, the above definition of a Gibbs state does not make sense. In Section \ref{sec:thermalization}, we will instead describe thermal equilibrium in infinite volume by KMS states on the quasilocal algebra, characterized by an equilibrium condition involving the Hamiltonian dynamics.

A local observable $a\in\SA$ such that $\omega_\infty(a)=0$ is called traceless. The space of traceless local observables is invariant under arbitrary automorphisms of $\SA$ and closed with respect to the commutator. One can expand every $a\in\SA$ as a finite linear combination of $1$ and products of on-site traceless observables. For a system of qubits, products of on-site Pauli matrices are a natural basis for the space of traceless local observables. It can be generalized to systems of $Q$-dimensional qudits as follows. On one qudit with orthonormal basis $\{|b\rangle\}_{b\in\Z/Q\Z}$, we can define the shift and clock operators 

$$
X|b\rangle=|b+1\rangle, \quad Z|b\rangle=\zeta^b|b\rangle,
$$
with $\zeta=e^{2\pi i/Q}$, which generalize the Pauli matrices to every local dimension (see Section II of Ref.~\cite{Hostens_2005}). They satisfy $X^Q=Z^Q=1$ and $ZX=\zeta XZ$, and reduce to the Pauli matrices $X$ and $Z$ for $Q=2$. Writing $X_j^\mu,Z_j^\mu$ for these operators on qudit $\mu\in\{1,\ldots,N\}$ at site $j\in\Z^d$, a product of the $X_j^\mu$ and $Z_j^\mu$ is specified up to a power of $\zeta$ by a configuration $q=(q_j)_{j\in\Z^d}$, where $q_j=(x_j^1,\ldots,x_j^N,z_j^1,\ldots,z_j^N)\in(\Z/Q\Z)^{2N}$ records the exponents of the $X$ and $Z$ operators at site $j$ and only finitely many $q_j$ are nonzero. 
A \textit{Pauli monomial} (or Weyl monomial) is an observable 
\begin{align*}
P_q=\prod_{j,\mu}(X_j^\mu)^{x_j^\mu}(Z_j^\mu)^{z_j^\mu},
\end{align*}
which is unitary, with $P_0=1$. Then
$$
P_q P_{q'}= \zeta^{\sum_{j,\mu} z^\mu_j {x'}^\mu_j} P_{q+q'},
$$ 
and since $X^xZ^z$ is traceless unless $x=z=0$, Pauli monomials are orthonormal, $\omega_\infty(P_q^*P_{q'})=\delta_{q,q'}$. The $Q^{2N|\Gamma|}=\dim\mathscr{A}_\Gamma$ monomials supported in $\Gamma$ thus form a basis of $\mathscr{A}_\Gamma$, so every $a\in\mathscr{A}_\Gamma$ uniquely expands as $a=\sum_q\omega_\infty(P_q^*a)P_q$. The support of $a$ is the union of supports of all $q$ contributing to the expansion.

One period of Floquet evolution acts on local observables by a map $\alpha$. Reversibility requires $\alpha$ to be a $*$-automorphism of $\mathscr{A}$ and locality further requires a uniform bound on how far an observable can spread in one period. Using the lattice distance $\dist(i,j)=\max_{1\leq a\leq d}|i_a-j_a|$ and denoting by $\Gamma^r$ the sites at distance at most $r$ from $\Gamma$, we require a finite $r$, independent of the region and its position, such that
\begin{align*}
\alpha^{\pm1}(\mathscr{A}_\Gamma)\subseteq\mathscr{A}_{\Gamma^r}
\quad\text{for every finite }\Gamma.
\end{align*}
A $*$-automorphism with this property is called a \textit{Quantum Cellular Automaton}, or QCA, with its repeated application giving the discrete-time \textit{Floquet dynamics} considered here. In particular, after $n\ge0$ periods, a traceless  observable initially supported in $\Gamma$ is supported within $\Gamma^{nr}$, so locality conveniently bounds the rate at which support can spread.

The automorphism description generalizes the Heisenberg evolution of a finite system, $\alpha(a)=U^*aU$, where $U$ is the unitary evolution over one period. The identity $\text{Tr}(U\rho U^*a)=\text{Tr}(\rho\alpha(a))$ shows that the expectation of $a$ in an initial state $\omega$ becomes $\omega(\alpha^n(a))$ after $n$ periods. The infinite-temperature state is preserved by every QCA, since $\omega_\infty\circ\alpha$ is again a normalized tracial state and uniqueness gives $\omega_\infty\circ\alpha=\omega_\infty$. Since a QCA need not conserve energy, this invariant state of maximal entropy is the natural equilibrium state, and we say that an initial state $\omega$ is \textit{thermalized} by $\alpha$ if $\lim_{n\to\infty}\omega(\alpha^n(a))=\omega_\infty(a)$ for every $a\in\mathscr{A}$. Equivalently, $\omega$ is thermalized by $\alpha$ if and only if $\lim_{n\to\infty}\omega(\alpha^n(P_q))=0$ for every nonzero $q$.

To make the problem tractable, we follow \cite{CQCA2,kapustin2026chaosthermalization} and work with QCAs which are \textit{Clifford}, meaning they carry each Pauli monomial to a scalar multiple of another, with $\alpha(P_q)=\chi(q)P_{Lq}$, where $|\chi(q)|=1$. This extends the finite-system definition of generalized Clifford operations in Section II of Ref.\cite{Hostens_2005} to the local observable algebra, allowing the evolution rule to depend on position. Since $\alpha$ preserves products and is invertible, $q\mapsto Lq$ is a $\Z/Q\Z$-linear bijection of configurations, and $\alpha^n(P_q)=\chi_n(q)P_{L^nq}$ with $|\chi_n(q)|=1$. This implies  $\#\supp(\alpha^n(P_q))=\#\supp(L^nq)$ and motivates the following definition\footnote{Ref. \cite{PV1} uses the term ``diffusive'' instead of ``strongly diffusive'' and defines it for abelian cellular automata rather than Clifford QCAs.}\cite{PV1,kapustin2026chaosthermalization}:
\begin{definition}[Strong diffusivity]
A Clifford QCA $\alpha$ is strongly diffusive if, for every nonzero configuration $q$,
\begin{align*}
\lim_{n\to\infty}\#\supp(L^nq)=\infty.
\end{align*}
\end{definition}
Refs. \cite{PV1,kapustin2026chaosthermalization} also define weak diffusivity (called ``diffusivity-in-density'' in \cite{PV1}) which only requires that for every $q\ne0$ there be a set $J_q\subseteq\N$ of density one along which the same support size diverges. We do not need this notion in this paper.

To simplify even further, we will assume that $\alpha$ commutes with arbitrary spatial translations. It is convenient to regard a finitely supported function $q:\Z^d\to (\Z/Q\Z)^{2N}$, $j\mapsto q_j$, as a Laurent polynomial with values in $(\Z/Q\Z)^{2N}$ via
$$
q=\sum_{j\in\Z^d} q_j u^j,\quad u^j:=u_1^{j_1}\cdots u_d^{j_d},
$$
so that a translation by $m\in \Z^d$ acts by $q\mapsto u^m q$. Then translational invariance of $\alpha$  implies 
$$
L(u^m q)=u^mLq,\quad\forall m\in\Z^d.
$$
It will also be convenient to introduce a ring $\R_Q=(\Z/Q\Z)[u_1^{\pm1},\ldots,u_d^{\pm1}]$, then $q$ is an element of a free $\R_Q$-module $\R^{2N}_Q$, and $L$ is an $\R_Q$-linear map. Its columns are the finitely supported images of the $2N$ standard configurations at the origin, so $L$ is represented by a $2N\times2N$ matrix over $\R_Q$. The inverse automorphism has the same properties, and thus $L\in\GL(2N,\R_Q).$ 

For translationally-invariant $\alpha$, preservation of the commutation relations of Pauli monomials is equivalent to the pseudo-unitarity condition $\bar L^TJL=J$, where $J=\left(\begin{smallmatrix}0&-I_N\\ I_N&0\end{smallmatrix}\right)$ and the bar replaces each $u_i$ by $u_i^{-1}$. Conversely, for prime $Q$, every $2N\times2N$ Laurent-polynomial matrix satisfying this condition is the induced map of some translationally-invariant Clifford QCA, after choosing suitable phases for the images of the Pauli generators (see Ref.\cite{Schlingemann_2008} and Ref.\cite{Haah_2021} for the generalization). In this paper, pseudo-unitarity of $L$ will not be important, i.e. we will only use that $L\in \GL(D,\R_Q)$ for some integer $D$. Such a matrix specifies an invertible abelian cellular automaton \cite{PV1,HRT2020}. Accordingly, we call an $L\in\GL(D,\R_Q)$ \emph{strongly diffusive} if $\#\supp(L^nq)\to\infty$ for every nonzero $q\in\R_Q^D$. In \cite{PV1} such cellular automata were called diffusive. 

Our primary concern will be the behavior of $\#\supp(L^n q)$ as $n\to\infty$. We will use a shorthand $|q|=\#\supp(q)$ and call it the Hamming weight of $q\in\R_Q^D$. More generally, we make the following definition.
\begin{definition}[Hamming weight]
\label{Hammingweight}
Let $A$ be an abelian group, written additively, and let $d\ge1$. $A$-valued Laurent polynomials
form the abelian group
\[
 A[u_1^{\pm1},\ldots,u_d^{\pm1}]
 :=\bigoplus_{m\in\Z^d}A.
\]
Let $x$ be an $A$-valued Laurent polynomial:
\[
 x=\sum_{m\in\Z^d}x_m u^m,
 \qquad x_m\in A,\qquad
 u^m=u_1^{m_1}\cdots u_d^{m_d}.
\]
The \emph{support} and \emph{Hamming weight} of $x$ are
\[
 \supp x:=\{m\in\Z^d:x_m\ne0\},
 \qquad |x|:=\#\supp x.
\]
In particular, $|0|=0$. The Hamming weight of $x$ is invariant under spatial translations, $|u^kx|=|x|$ for $k\in\Z^d$.
\end{definition}

Since moving a configuration through the lattice does not change its Hamming weight, the evident obstruction to strong diffusivity is a nonzero $q$ that reappears after some number of periods, possibly displaced, which brings one to the following definition:

\begin{definition}[Soliton]
\label{def:soliton}
Let $L\in\GL(D,\R_Q)$. A nonzero $q\in\R_Q^D$ is a \textit{soliton} of $L$ if $L^nq=u^mq$ for some $n\geq1$ and $m\in\Z^d$, and $L$ is called \textit{aperiodic} if it admits no soliton.
\end{definition}
The orbit of a soliton consists of shifted copies of finitely many configurations, so its Hamming weight remains bounded. Thus strong diffusivity implies aperiodicity. The main result of the next section is the converse: aperiodicity implies strong diffusivity. We first prove it for prime $Q=p$, treating qubits and prime-dimensional qudits together (Theorem \ref{thm:weakstrong}), since $\Z/p\Z$ is then a field and $L$ can be studied through its eigenvalues. We then pass from primes to prime powers and finally to arbitrary $Q$ by the Chinese remainder theorem (Theorem \ref{thm:diffusive_general_qudits}). Since pseudo-unitarity of $L$ is not used, this also proves the equivalence of aperiodicity and strong diffusivity for arbitrary invertible abelian cellular automata with alphabet $(\Z/Q\Z)^D$.

The algebra of Pauli matrices for general $Q\geq 2$ can be regarded as a quantization of the Poisson algebra of smooth functions on $T^2=\RR^2/(2\pi\Z)^2$ with coordinates $x,z$. The generators $X$ and $Z$ are identified with the quantization of $\exp(ix)$ and $\exp(iz)$, and the commutation relation $ZX=\zeta XZ$ corresponds to the Poisson bracket $\{x,z\}=1$ if we set the Planck constant $\hbar$ to be $2\pi/Q$. The relation $ZX=\zeta XZ$ describes a quantum torus. In any irreducible representation of this algebra $X^Q$ and $Z^Q$ are scalar phases. Rescaling them, we may assume that $X^Q=Z^Q=1$. The resulting representation is unique and $Q$-dimensional. 

A Clifford QCA has a natural classical analog: an automorphism of the infinite-dimensional abelian group
$$
M=\prod_{j\in\Z^d} T^{2N}
$$
which is finite-range in an obvious sense and preserves the symplectic structure. Automorphisms of this kind are infinite-dimensional analogs of the celebrated Arnold's cat map $T^2\to T^2$ \cite{Arnold}. If one imposes in addition invariance with respect to translations of $\Z^d$, such an automorphism is described by a pseudo-unitary element  $L\in \GL(2N,\Z[u_1^{\pm1},\ldots,u_d^{\pm1}])$ which describes how the characters of the group $M$ transform \cite{kapustin2026thermalizationmanybodyclassicalfloquet}. Reducing $L$ modulo $Q$ gives a pseudo-unitary $L_Q\in \GL(2N,\R_Q)$  corresponding to a translationally-invariant Clifford QCA. Thus, as far as the matrices $L$ are concerned,\footnote{In the quantum case, a pseudo-unitary $L_Q\in \GL(2N,\R_Q)$ does not determine a translationally invariant Clifford QCA uniquely, the ambiguity being conjugation by on-site Pauli matrices. This is a manifestation of the well-known quantization ambiguities.} quantization is reduction modulo $Q=2\pi/\hbar$.

\section{Aperiodicity and strong diffusivity}
\label{sec:strong-diffusivity}

Fix a prime $p$ and a spatial dimension $d\ge1$, and put
\[
\R=\F_p[u_1^{\pm1},\ldots,u_d^{\pm1}],\qquad
\K=\operatorname{Frac}(\R)=\F_p(u_1,\ldots,u_d).
\]

We work with $L\in\GL(D,\R)$ for arbitrary $D\ge1$. Passing to the fraction field $\K$ allows us to regard $L$ as a linear map on $\K^D$ and hence we can use finite-dimensional linear algebra. One can take $D=2N$ to specialize to translationally-invariant Clifford QCAs. We will need two main elementary properties of $\R$. Firstly, its invertible elements (or units) are exactly 
$$
\R^\times=\{c u^\mu:c\in\F_p^\times,\ \mu\in\Z^d\},
$$ 
so multiplication by a unit preserves Hamming weight. 
Secondly, a polynomial whose leading coefficient is one (i.e. \textit{monic}), has the following useful property: if its coefficients lie in $\R$, so do those of every monic factor over $\K$.
This follows from Gauss's lemma because $\R$ is a unique factorization domain, obtained from a polynomial ring over a field by inverting the variables. This will allow us to return from linear algebra over a field to finite Laurent polynomials.

As in \cite{kapustin2026thermalizationmanybodyclassicalfloquet},
the behavior of $|L^n q|$ at large $n$ is controlled by irreducible factors of the characteristic polynomial of
$L$ and the associated modules over $\R$. Let $f\in\R[T]$ be monic and irreducible over $\K$.  We choose a root $\lambda$ of $f$ in an algebraic closure of $\K$, and set $\E=\K(\lambda)$, $r=\deg f=[\E:\K]$, and $\OO=\R[\lambda]\subset \E$. Since $f$ is monic and is the minimal polynomial of $\lambda$ over $\K$, evaluation at $\lambda$ induces an isomorphism $\OO\simeq\R[T]/(f)$. Consequently, $\OO$ is a free $\R$-module with basis $(1,\lambda,\ldots,\lambda^{r-1})$, and  every $\eta\in\OO$ has a unique expression $\eta=\sum_{i=0}^{r-1}a_i(u)\lambda^i$, where $a_i(u)\in\R$. Collecting equal powers of $u$, we can equivalently write $\eta=\sum_{j\in\Z^d}c_j u^j$, where $c_j\in V:=\operatorname{span}_{\F_p}\{1,\lambda,\ldots,\lambda^{r-1}\}$ and only finitely many $c_j$ are nonzero. Thus we can identify $\OO$ with the space of $V$-valued Laurent polynomials, and any $\eta\in\OO$ has a well-defined Hamming weight $|\eta|$. 

Since the Hamming weight is translationally-invariant, the number of elements of $\OO$ with a fixed positive Hamming weight is infinite. However, there is another function on $\OO$ whose level sets intersected with the level sets of the Hamming weight turn out to be finite: the algebraic field norm. Recall that every  $\eps\in\E$ has an algebraic field norm valued in $\K$ (first introduced in \cite{Dedekind1882}): 
$$\Norm_{\E/\K}(\eps):=\det_{\K}\bigl(\mu_\eps:\E\longrightarrow\E\bigr),$$ 
where $\mu_\eps$ is the $\K$-linear map given by multiplication by $\eps$. Here, $\E$ is regarded as an $r$-dimensional vector space over $\K$. In the power basis $(1,\lambda,\ldots,\lambda^{r-1})$, the matrix $M_\eps$ of this map has columns given by the coordinates of $\eps,\eps\lambda,\ldots, \eps\lambda^{r-1}$, so the field norm is an ordinary matrix determinant, independent of the basis used to compute it. If $\eps\neq 0$, multiplication by $\eps$ is invertible, so $\Norm_{\E/\K}(\eps)\neq 0$. If $\eps$ happens to lie in $\OO$, then its algebraic field norm takes values in $\R$.

The properties of the field norm needed below follow directly from $M_{\varepsilon\theta}=M_\varepsilon M_\theta$ and $M_{c\varepsilon}=cM_\varepsilon$:
\begin{align*}
\Norm_{\E/\K}(\varepsilon\theta)
&=\Norm_{\E/\K}(\varepsilon)\Norm_{\E/\K}(\theta), \\
\Norm_{\E/\K}(c\varepsilon)&=c^r\Norm_{\E/\K}(\varepsilon),
\end{align*}
where $\varepsilon,\theta \in \E$, $ c\in \K$. In particular, $\Norm_{\E/\K}(c)=c^r$. Writing $\eps=\sum_{i=0}^{r-1}a_i\lambda^i$, we also have  $M_\eps=\sum_{i=0}^{r-1}a_iM_{\lambda^i}$ so the norm is a homogeneous polynomial of degree $r$ in the coefficient functions $a_i$. Performing a translation preserves the Hamming weight but changes the field norm according to $\Norm_{\E/\K}(u^m\eta)=u^{rm}\Norm_{\E/\K}(\eta)$.
The following lemma strengthens this observation: only a finite number of nonzero elements of $\OO$ can have a bounded Hamming weight and a prescribed field norm. We will later apply it to a suitably translated and rescaled
component of an orbit. If the latter then returns to bounded weight infinitely often, that component must repeat, implying that $L$ admits a soliton.

\begin{lemma}\label{lem:finitetheorem}
The set $\mathscr{S}(\Delta,K_0):=\{\eta\in\OO \text{ s.t. } \Norm_{\E/\K}(\eta)=\Delta,\, |\eta|\leq K_0\} $ is finite $\forall \Delta\in\R\setminus\{0\}$ and $K_0\in\N$.
\end{lemma}

\begin{proof}
Since $V$ is finite and $\Delta\neq0$, it suffices to fix $1\leq k\leq K_0$ and nonzero coefficients $c_1,\ldots,c_k\in V$, and prove that only finitely many tuples of pairwise distinct sites $m_1,\ldots,m_k\in\Z^d$ satisfy
\begin{equation}\label{eq:normeq}
\Norm_{\E/\K}\bigl(\eta(m)\bigr)=\Delta,
\qquad \eta(m)=\sum_{i=1}^k c_i u^{m_i}.
\end{equation}

First, let us show that for a fixed choice of $c_1,\ldots,c_k$, all tuples of pairwise distinct sites $m_1,\ldots,m_k$ satisfying (\ref{eq:normeq}) can be grouped into equivalence classes labeled by partitions of a finite set $I$. The set $I$ depends only on $c_1,\ldots,c_k$, $\Delta$, and the chosen field extension $\E$. 

For $a\in\E$, let $M_a$ be its multiplication matrix in the power basis. If $a\in\OO$, then $M_a\in\operatorname{Mat}(r,\R)$. Hence
\[
\mathcal N(Z_1,\ldots,Z_k)=\det\Bigl(\sum_{i=1}^k Z_i M_{c_i}\Bigr)
\in\R[Z_1,\ldots,Z_k]
\]
is homogeneous of degree $r$, and $\mathcal N(u^{m_1},\ldots,u^{m_k})=\Norm_{\E/\K}(\eta(m))$.
Expanding the finite Laurent polynomial $\mathcal N(Z)-\Delta$ into monomials gives
\begin{equation}\label{thmI:affine}
\mathcal N(u^{m_1},\ldots,u^{m_k})-\Delta
=\sum_{\nu\in I}\gamma_\nu u^{L_\nu(m)},\qquad
L_\nu(m)=\delta_\nu+\sum_{i=1}^k a_{\nu i}m_i,
\end{equation}
where $I$ is finite, $\gamma_\nu\in\F_p^\times$, $\delta_\nu\in\Z^d$, and $a_{\nu i}\in\N_0$. Terms coming from $\Delta$ have all $a_{\nu i}=0$. 

For a solution $m$, define an equivalence relation on $I$ by
\[
\nu\sim_m\mu\quad\Longleftrightarrow\quad L_\nu(m)=L_\mu(m).
\]
Its equivalence classes partition the indexed terms according to equal exponents. Each block $B$ of the partition satisfies $\sum_{\nu\in B}\gamma_\nu=0$ in $\F_p$, because its terms contribute to the same Laurent coefficient in~\eqref{thmI:affine}. We call each block a cancellation block. 

Second, we will show that for each partition of $I$, there is at most one tuple of pairwise distinct sites $m_1,\ldots,m_k$ which satisfies (\ref{eq:normeq}). We will argue by contradiction. Suppose $m\neq n$ are two distinct tuples of pairwise distinct sites solving~(\ref{eq:normeq}) and inducing the same partition. Choose a coordinate $s\in\{1,\ldots,d\}$ for which
\[
h_i=(n_i)_s-(m_i)_s\qquad 1\le i\le k
\]
are not all zero. If $\nu,\nu'$ belong to the same block, then
\[
L_\nu(m)=L_{\nu'}(m),\qquad L_\nu(n)=L_{\nu'}(n),
\]
so their $s$-th coordinates give
$\sum_i(a_{\nu i}-a_{\nu'i})h_i=0$.
Thus the exponent vectors in each block remain equal after
$m_i\mapsto m_i+t h_i e_s$, where $e_s$ is the $s$-th coordinate
vector and $t\in\Z$. The coefficients in each block still sum
to zero, and hence
\begin{equation}\label{thmI:line}
\Norm_{\E/\K}\Bigl(\sum_{i=1}^k c_i u^{m_i}u_s^{t h_i}\Bigr)
=\Delta, \qquad\forall t\in\Z.
\end{equation}
Positions may coincide and different blocks may merge, but each
original cancellation block continues to contribute zero.

Introduce an independent variable $X$ and set
\begin{align*}
H(X)&=\sum_{i=1}^k c_i u^{m_i}X^{h_i}\in\E[X,X^{-1}],\\
G(X)&=\det\Bigl(\sum_{i=1}^k u^{m_i}X^{h_i}M_{c_i}\Bigr)
\in\K[X,X^{-1}].
\end{align*}
Then \eqref{thmI:line} gives
$$
G(u_s^t)=\Delta, 
\qquad\forall t\in\Z.
$$
Choose $h\geq0$ such that
\[
F(X):=X^h\bigl(G(X)-\Delta\bigr)\in\K[X].
\]
Then $F(u_s^t)=0$ for every integer $t\geq0$. These are infinitely many distinct roots in $\K$, since $u_s$ is an indeterminate. A nonzero polynomial of degree $N$ over any field has at most $N$ distinct roots, by the factor theorem and induction on the degree. Hence $F=0$, and thus 
\begin{equation}\label{thmI:constant}
G(X)=\Delta.
\end{equation}

Collecting equal powers of $X$, write
\[
H(X)=\sum_q A_qX^q,
\qquad A_q=\sum_{i:h_i=q}c_i u^{m_i}.
\]
Whenever the index set in this sum is nonempty, $A_q\neq0$: the $m_i$ are distinct, the $c_i$ are nonzero elements of $V$, and the expansion of an element of $\OO$ in powers of $u$ with coefficients in $V$ is unique.

Let $a=\min_i h_i$ and $b=\max_i h_i$. Then $A_a,A_b\neq0$ and
\[
G(X)=\det\Bigl(\sum_{q=a}^b M_{A_q}X^q\Bigr).
\]
Every term in this element of $\K[X,X^{-1}]$ has exponent between $ra$ and $rb$. The coefficients at the two extremes are respectively
\begin{align*}
    [X^{ra}]G(X)=\det M_{A_a}=\Norm_{\E/\K}(A_a)\neq0, \\
    [X^{rb}]G(X)=\det M_{A_b}=\Norm_{\E/\K}(A_b)\neq0.
\end{align*}
Thus the lowest and highest exponents of $G$ are exactly $ra$ and $rb$. Equation~\eqref{thmI:constant}, with $\Delta\neq0$, implies $ra=rb=0$, hence $a=b=0$. All $h_i$ vanish, contradicting the choice of $s$.

Each partition of $I$ therefore admits at most one tuple of pairwise distinct sites $m_1,\ldots,m_k$ satisfying (\ref{eq:normeq}). There are finitely many partitions and finitely many choices of $k$ and $(c_1,\ldots,c_k)$, so $\mathscr S(\Delta,K_0)$ is finite.
\end{proof}



For a nonzero configuration $v\in\R^D$, the familiar normal-mode picture suggests extracting a component of the orbit $L^nv$ whose time dependence is simply $\lambda^n\eta$, with $\eta\ne0$. Over an algebraically closed field, Jordan normal form guarantees such a component. The next lemma constructs it directly in a finite extension of $\K$, using a quotient of the $\K$-linear span of the orbit. After extending the quotient map linearly and clearing denominators, the extraction is represented by a matrix over $\R$. Consequently, bounded Hamming weight along the original orbit gives bounded Hamming weight along the extracted orbit, up to a fixed multiplicative constant.

\begin{lemma}
\label{lemma}
Let $L\in\GL(D,\R)$ and $0\neq v\in\R^D$. Then there exist a monic polynomial $f\in\R[T]$, irreducible over $\K$, with $r=\deg{f}$, a field extension $\E=\K(\lambda)$ with $f(\lambda)=0$, an element $0\neq\eta\in\OO:=\R[\lambda]$, and a matrix $S\in\operatorname{Mat}(r\times D,\R)$ such that $S(L^nv)=\lambda^n\eta$ for every $n\geq0$, where $\R^r$ is identified with $\OO$ through the basis $(1,\lambda,\ldots,\lambda^{r-1})$. Moreover, $\lambda$ is an eigenvalue of $L$ over $\E$, and $a:=\Norm_{\E/\K}(\lambda)=(-1)^r f(0)=c u^\mu$ for some $c\in\F_p^\times$ and $\mu\in\Z^d$.
\end{lemma}

\begin{proof}
Let $g\in\K[T]$ be the monic polynomial of least degree such that
$g(L)v=0$. Such a polynomial exists by the Cayley--Hamilton theorem,
and it is nonconstant because $v\neq0$. Polynomial division shows that
$g$ divides every polynomial annihilating $v$; in particular,
$g\mid\chi_L$.

Choose a monic irreducible factor $f$ of $g$, and put
\[
\E=\K[T]/(f),\qquad
\lambda=T\bmod f,\qquad r=\deg f.
\]
We use the following consequence of Gauss's lemma: over a UFD, the
monic factors in the fraction field of a monic polynomial over the ring
also have coefficients in the ring. Since
$\R$ is a UFD and $f\mid\chi_L$,
this gives
\[
f\in\R[T],\qquad
\chi_L=fh\quad\text{with }h\in \R[T].
\]
Thus $\OO=\R[\lambda]$ has $\R$-basis
$(1,\lambda,\ldots,\lambda^{r-1})$.

On the subspace $W=\K[L]v\subseteq \K^D$, define a map 
$$
\varphi:W\longrightarrow\E,
\qquad \varphi\bigl(P(L)v\bigr)=P(\lambda).
$$
This map is well defined: if $P(L)v=0$, then $g\mid P$, hence $f\mid P$
and $P(\lambda)=0$. It is $\K$-linear and satisfies
$$
\varphi(L^nv)=\lambda^n, \qquad \forall n\geq0.
$$
Extend $\varphi$ to a $\K$-linear map
$\widetilde\varphi:\K^D\to\E$, and let
$A\in\operatorname{Mat}(r\times D,\K)$ be its matrix in the
standard basis of $\K^D$ and the power basis of $\E$.
Choose $0\neq \eta\in\R$ clearing the denominators of all entries
of $A$, and set
$$
S=\eta A\in\operatorname{Mat}(r\times D,\R),
\qquad \eta\in\OO\setminus\{0\}.
$$
Identifying $\R^r$ with $\OO$ through the power basis,
we obtain
$$
S(L^nv)=\eta\,\varphi(L^nv)=\eta\lambda^n=\lambda^n\eta
\qquad(n\geq0).
$$

Finally, $f\mid\chi_L$ implies $\chi_L(\lambda)=0$, so $\lambda$
is an eigenvalue of $L$ over $\E$. Since $L$ is invertible over $\R$,
$$
f(0)h(0)=\chi_L(0)=(-1)^D\det L\in\R^\times.
$$
Consequently $f(0)$ is a unit. Multiplication by $\lambda$ in
the power basis has the companion matrix of $f$, so
$$
\Norm_{\E/\K}(\lambda)=(-1)^r f(0)=c u^\mu
$$
for some $c\in\F_p^\times$ and $\mu\in\Z^d$, as required.
\end{proof}

Combining this result with Lemma \ref{lem:finitetheorem}, one can easily deduce that if $|L^n q|$ does not diverge as $n\to\infty$, then $L$ must admit a soliton.

\begin{theorem}\label{thm:weakstrong}
Let $p$ be prime, $d\ge1$, and
$\R=\F_p[u_1^{\pm1},\ldots,u_d^{\pm1}]$.
A matrix $L\in\GL(D,\R)$ is strongly diffusive
if and only if there are no $0\neq q\in\R^D$, $n_0\geq1$,
and $M\in\Z^d$ such that
\[
L^{n_0}q=u^Mq.
\]
In particular, a translationally-invariant Clifford QCA of prime
qudit dimension $p$ is strongly diffusive if and only if it is
aperiodic.
\end{theorem}

\begin{proof}
If $L^{n_0}q=u^Mq$ with $q\neq0$, then
$L^{kn_0}q=u^{kM}q$ for every $k\geq0$. Translation preserves site
weight, so $|L^{kn_0}q|=|q|$ and $L$ is not strongly diffusive.

Conversely, suppose $L$ is not strongly diffusive. Then there are
$0\neq v\in\R^D$ and $K_0\in\N$ such that
$|L^nv|\leq K_0$ for infinitely many $n\geq0$.
Apply Lemma~\ref{lemma}, obtaining
$\E=\K(\lambda)$, $r=[\E:\K]$,
$\OO=\R[\lambda]$, $0\neq\eta\in\OO$,
and $S\in\operatorname{Mat}(r\times D,\R)$ with
\[
S(L^nv)=\lambda^n\eta,
\qquad
a:=\Norm_{\E/\K}(\lambda)=c u^\mu
\]
for some $c\in\F_p^\times$ and $\mu\in\Z^d$; moreover, $\lambda$ is an eigenvalue of $L$.
Writing $S(u)=\sum_{t\in F}S_tu^t$ with $F\subset\Z^d$ finite,
we have
\[
\supp(Sw)\subseteq\supp(w)+F,
\qquad |Sw|\leq C|w|,\qquad C=|F|.
\]
Thus $|\lambda^n\eta|\leq CK_0$ at all the chosen times.

Choose $j\in\{0,\ldots,r-1\}$ such that infinitely many of these
times have the form $n=rk+j$. For the corresponding values of $k$, put
\[
z_k=a^{-k}\lambda^{rk+j}\eta\in\OO.
\]
Multiplication by the unit $a^{-k}=c^{-k}u^{-k\mu}$ preserves the Hamming weight, and the norm
of a scalar $b\in\K$ is $b^r$. Hence
\[
|z_k|\leq CK_0,
\qquad
\Norm_{\E/\K}(z_k)
=a^{-kr}a^{rk+j}
  \Norm_{\E/\K}(\eta)
=\Delta',
\]
where
$\Delta'=a^j\Norm_{\E/\K}(\eta)
\in\R\setminus\{0\}$ is independent of $k$.
Lemma~\ref{lem:finitetheorem} therefore implies that only finitely many
values of $z_k$ occur. Choose $k_1<k_2$ with $z_{k_1}=z_{k_2}$.
Canceling the nonzero factors in $\E$ and setting
$\ell=k_2-k_1>0$ gives
\[
\lambda^{r\ell}=a^\ell=c^\ell u^{\mu\ell}.
\]

Since $c^{p-1}=1$, raising this equality to the power $p-1$
gives $\lambda^{r\ell(p-1)}=u^{\mu\ell(p-1)}$.
As $\lambda$ is an eigenvalue of $L$, the matrix
$L^{r\ell(p-1)}-u^{\mu\ell(p-1)}I_D$ is singular over $\E$.
Its entries lie in $\K$, so its determinant already vanishes
in $\K$ and it has a nonzero kernel vector in $\K^D$.
Clearing denominators gives $0\neq q\in\R^D$ with
\[
L^{r\ell(p-1)}q=u^{\mu\ell(p-1)}q.
\]
Thus failure of strong diffusivity produces a soliton, proving the converse.
\end{proof}

Now we generalize to an arbitrary qudit dimension $Q$. The idea is to reduce the case $\R_Q=\Z/Q\Z[u_1^{\pm1},\ldots,u_d^{\pm1}]$  to that of $\R_p=\F_p[u_1^{\pm1},\ldots,u_d^{\pm1}]$ where $p$ is prime. 

\begin{theorem}\label{thm:diffusive_general_qudits}
For every integer $Q\geq2$, a matrix $L\in\GL(D,\R_Q)$
is strongly diffusive if and only if there are no
$0\neq v\in \R_Q^D$, $n\geq1$, and $m\in\Z^d$ such that
\[
L^nv=u^mv.
\]
\end{theorem}

\begin{proof}
For prime $Q=p$, this is Theorem~\ref{thm:weakstrong}.
We reduce the general case to that theorem in two steps.

\emph{Prime-power dimension.}
Let $Q=p^e$ and let $\overline L\in\GL(D,\R_p)$ be
the reduction of $L$ modulo $p$. We are going to show that $L$ is strongly diffusive (resp. aperiodic) if and only if $\overline L$ is strongly diffusive (resp. aperiodic). Then Theorem~\ref{thm:weakstrong} implies that strong diffusivity is equivalent to aperiodicity for a prime-power $Q$. 

Consider the map
\[
\iota:\R_p^D\longrightarrow \R_{p^e}^D,
\qquad \iota(\overline w)=p^{e-1}w,
\]
where $w$ is any lift of $\overline w$. It is well defined, injective, 
support-preserving, and commutes with spatial translations. Its image is $p^{e-1}\R_{p^e}^D$, and
$L\iota=\iota\overline L$. Therefore for a nonzero $\overline q\in\R_p^D$ we have $|{\overline L}^n{\overline q}|=|L^n \iota({\overline q})|$, and by injectivity of $\iota$ strong diffusivity of $L$ implies that of $\overline L$. Also, a soliton of $\overline L$ lifts to a soliton of $L$, and thus aperiodicity of $L$ implies that of ${\overline L}$.

For the reverse implications, every $0\neq v\in \R_{p^e}^D$ has
a nonzero scalar multiple in the image of $\iota$. Indeed, let
$a<e$ be the largest integer for which $v\in p^a\R_{p^e}^D$.
Then
$$
0\neq w=p^{e-1-a}v\in p^{e-1}\R_{p^e}^D,
\qquad |L^nw|\leq |L^nv|\quad \forall n\geq0.
$$
If $\overline L$ is strongly diffusive, this inequality implies
strong diffusivity of $L$. If $v$ is a soliton of $L$, then $w$ is a
nonzero soliton, and applying $\iota^{-1}$ gives a soliton of
$\overline L$. Hence aperiodicity of $\overline L$ implies that of $L$.

\emph{Arbitrary qudit dimension.}
For $Q=\prod_\alpha p_\alpha^{e_\alpha}$, the Chinese remainder
theorem gives
\[
\R_Q\cong\prod_\alpha \R_{p_\alpha^{e_\alpha}},
\]
and $L$ acts componentwise. The support of a configuration is the
union of the supports of its components, so $L$ is strongly
diffusive exactly when every component is strongly diffusive.
A soliton in one component embeds by setting all other components
to zero, while a soliton in the full module projects to a nonzero
soliton in at least one component. The prime-power reduction and
the prime-field result now prove the theorem.
\end{proof}

The argument also shows that $L\in\GL(D,\R_Q)$ is
strongly diffusive if and only if its reduction modulo $p$ is
strongly diffusive for every prime divisor $p$ of $Q$.

\section{Quantitative growth}
\label{sec:quantitative-growth}

In this section we strengthen strong diffusivity to a logarithmic lower bound on
the Hamming weight. The coefficient of the logarithm will depend only
on the dynamics, not on the initial configuration. We first prove the
bound for prime qudit dimension, and then pass to arbitrary qudit dimension by reduction modulo primes.

Fix a prime $p$ and $d\ge1$, and put
\[
\R=\F_p[u_1^{\pm1},\ldots,u_d^{\pm1}],
\qquad \K=\F_p(u_1,\ldots,u_d).
\]
As in Section~\ref{sec:strong-diffusivity}, let $f\in\R[T]$
be monic and irreducible over $\K$, choose a root $\lambda$, and set
\[
\E=\K(\lambda),\qquad r=\deg f,\qquad
\OO=\R[\lambda],\qquad
V=\operatorname{span}_{\F_p}\{1,\lambda,\ldots,\lambda^{r-1}\}.
\]
We identify $\OO$ with the $V$-valued Laurent polynomials, so
$|\eta|$ and $\supp\eta\subset\Z^d$ have the meanings in
Definition~\ref{Hammingweight}. For $m\in\Z^d$, write
$\|m\|_\infty=\max_{1\le s\le d}|m_s|$.

The next lemma makes the fixed-norm finiteness lemma quantitative.

\begin{lemma}\label{lem:quantilemma}
For every $0\ne\Delta\in\R$ there is $H=H(f,\Delta)\ge1$
such that every $\eta\in\OO$ with
$\Norm_{\E/\K}(\eta)=\Delta$ satisfies
\begin{equation}\label{eq:quantitative-fixed-norm}
\max_{m\in\supp\eta}\|m\|_\infty
\le 2H(4r)^{k-1},\qquad k=|\eta|.
\end{equation}
In particular, the exponential base is independent of $\Delta$.
\end{lemma}

\begin{proof}
Write $\eta=\sum_{i=1}^k c_i u^{m_i}$ with distinct
$m_i\in\Z^d$ and $c_i\in V\setminus\{0\}$.
Let $M_c\in\operatorname{Mat}(r,\R)$ be the multiplication
matrix of $c$ in the power basis. As in the proof of
Lemma~\ref{lem:finitetheorem}, expanding
\[
\det\Bigl(\sum_{i=1}^k Z_iM_{c_i}\Bigr)-\Delta
\]
and substituting $Z_i=u^{m_i}$ gives
\[
0=\sum_{\nu\in I}\gamma_\nu u^{L_\nu(m)},\qquad
L_\nu(m)=\delta_\nu+\sum_{i=1}^k a_{\nu i}m_i.
\]
Here $\gamma_\nu\in\F_p^\times$, $\delta_\nu\in\Z^d$,
and each vector $a_\nu=(a_{\nu1},\ldots,a_{\nu k})$ has
nonnegative integer entries summing to $r$, or is zero for a
term coming from $\Delta$.

The offsets satisfy $\|\delta_\nu\|_\infty\le H$, uniformly
in $k$ and the $c_i$. Indeed, the matrices $M_c$, $c\in V$,
form a fixed finite collection, and a determinant term uses $r$
matrix entries. If $B$ bounds the infinity norms of all exponents
in these entries and $B_\Delta$ bounds those in $\Delta$, take
$H=\max\{1,rB,B_\Delta\}$.

Partition $I$ into cancellation blocks by
$\nu\sim\mu$ if $L_\nu(m)=L_\mu(m)$.
The coefficients $\gamma_\nu$ in each block sum to zero.
The equalities within the blocks give the vector equations
\begin{equation}\label{eq:quantitative-block-system}
\sum_{i=1}^k(a_{\nu i}-a_{\mu i})m_i
=\delta_\mu-\delta_\nu,\qquad \nu\sim\mu.
\end{equation}
Let $A$ be their integer coefficient matrix, with $k$ columns.
Each row has $\ell^1$-norm at most $2r$.

We claim that $\operatorname{rank}_{\Q}A=k$.
Otherwise choose $0\ne h\in\Z^k$ with $Ah=0$, and replace
\[
m_i\longmapsto m_i+t h_i e_1,\qquad t\in\Z,
\]
where $e_1$ is the first coordinate vector in $\Z^d$.
Every cancellation block retains its equal exponents and zero
coefficient sum, so the norm remains $\Delta$.
The positions remain pairwise distinct except at finitely many
values of $t$, and their union is unbounded. This produces
infinitely many elements of norm $\Delta$ and weight $k$,
contrary to Lemma~\ref{lem:finitetheorem}.

Choose $k$ independent rows of $A$ to obtain a nonsingular integer
matrix $A_0$. For each spatial coordinate $s$, the selected
equations have the form
\[
A_0\bigl((m_1)_s,\ldots,(m_k)_s\bigr)^T=b_s,
\qquad \|b_s\|_\infty\le2H.
\]
The same matrix $A_0$ is used for all $s$.
Its determinant has absolute value at least one. Hadamard's
inequality bounds each cofactor by $(2r)^{k-1}$, since every
row of the corresponding minor has Euclidean norm at most $2r$.
Cramer's rule therefore gives
\[
\max_i\|m_i\|_\infty
\le2Hk(2r)^{k-1}\le2H(4r)^{k-1}.
\]
The last inequality uses $k\le2^{k-1}$ for $k\ge1$.
\end{proof}

The second ingredient detects growth in time by a valuation.
Recall that a field extension is \emph{finite} if it is
finite-dimensional as a vector space, and \emph{finitely generated}
if it is generated by finitely many elements as a field.
A transcendence basis is an algebraically independent set over
which the extension is algebraic. A finitely generated algebraic
extension is finite.

For any field $F$, the degree valuation on $F(x)$ is
\begin{equation}\label{degvaluation}
v_\infty\left(\frac{P(x)}{Q(x)}\right)
=\deg Q-\deg P\qquad(P,Q\in F[x]\setminus\{0\}).
\end{equation}
It records the order of a zero or pole at infinity; in particular,
$v_\infty(x)=-1$. Multiplication adds these orders, while
cancellation in a sum can increase the order. The next lemma
constructs a valuation with a prescribed value on an element of
infinite multiplicative order. No restriction to transcendence
degree one is needed.

\begin{lemma}\label{lem:normalized-valuation}
Let $\LL$ be a finitely generated extension of a finite field $\F$,
and let $\xi\in\LL^\times$ have infinite multiplicative order.
There exists a rational valuation
$v:\LL\to\Q\cup\{+\infty\}$ such that
\begin{align*}
v(a)=+\infty&\quad\Longleftrightarrow\quad a=0,\\
v(ab)&=v(a)+v(b),\\
v(a+b)&\ge\min\{v(a),v(b)\},
\end{align*}
and $v(\xi)=-1$. Moreover, $v(c)=0$ for $c\in\F^\times$,
and $v(a^m)=m v(a)$ for $a\ne0$ and $m\in\Z$.
\end{lemma}

\begin{proof}
Every element algebraic over a finite field belongs to a finite
extension of that field. Its multiplicative order, if it is
nonzero, is therefore finite. Thus $\xi$ is transcendental over $\F$.
Extend $\{\xi\}$ to a transcendence basis
$\{\xi,t_2,\ldots,t_s\}$ of $\LL/\F$ and put
\[
F_0=\F(t_2,\ldots,t_s).
\]
For $s=1$, this means $F_0=\F$.
The extension $\LL/F_0(\xi)$ is algebraic and finitely generated,
hence finite. Equip $F_0(\xi)$ with the degree valuation in
$\xi$, as in \eqref{degvaluation}, treating $F_0$ as the
coefficient field.

By the valuation extension theorem this valuation extends to
$\LL$. For an algebraic extension, the extended value group
embeds in the divisible hull of the original value group.
Since the latter is $\Z$, the extension can be taken
rational-valued, with its restriction to $F_0(\xi)$ equal to
$v_\infty$; see
\cite[Corollaries~2.4 and~3.4]{WeimannRoeValuedFields}.
In particular, $v(\xi)=-1$ and $v(c)=0$ for $c\in\F^\times$.
Multiplicativity gives $v(1)=0$, $v(a^{-1})=-v(a)$,
and the formula for integer powers.
\end{proof}

Geometrically, treating $t_2,\ldots,t_s$ as parameters in the coefficient field $F_0$ lets us view $\LL$ as the field of rational functions of a normal curve $C$ over $F_0$. These are the meromorphic functions on $C$ in the algebraic sense. The extension $\LL/F_0(\xi)$ realizes this curve as a finite algebraic cover of the projective line with coordinate $\xi$, and choosing an extension of the valuation at infinity corresponds to choosing a point $P$ on the curve above infinity. At this point, $\text{ord}_P(g)$ records the integer order of a zero or pole of a nonzero function $g$, with negative values assigned to poles. Since $\xi$ has a pole of some order $e>0$ at $P$, the normalization $v(g)=\operatorname{ord}_P(g)/e$ gives $v(\xi)=-1$. Thus, the rational values in the lemma can be seen to arise from rescaling integer orders of vanishing.

\begin{corollary}\label{cor:valuationonE}
Let $L\in\GL(D,\R)$ be soliton-free, let $\lambda$ be a
root of its characteristic polynomial, and put $\E=\K(\lambda)$.
For any $c\in\F_p^\times$, $\mu\in\Z^d$, and integer $\ell>0$,
the element
\[
\xi=(c u^\mu)^{-1}\lambda^\ell
\]
has infinite multiplicative order. There is a rational valuation
on $\E$ with $v(\xi)=-1$.
\end{corollary}

\begin{proof}
If $\xi^k=1$ for some $k>0$, then
$\lambda^{\ell k(p-1)}=u^{\mu k(p-1)}$.
Since $\lambda$ is an eigenvalue of $L$ over $\E$, the matrix
\[
L^{\ell k(p-1)}-u^{\mu k(p-1)}I_D
\]
is singular over $\E$. Its entries lie in $\K$, so it is
already singular over $\K$. A nonzero kernel vector, after
clearing denominators, gives a soliton in $\R^D$, a contradiction.
The field $\E=\F_p(u_1,\ldots,u_d,\lambda)$ is finitely
generated over $\F_p$, so Lemma~\ref{lem:normalized-valuation}
applies.
\end{proof}

For a Laurent monomial, valuation is linear in the exponent
vector. For a sum, cancellation can increase valuation, so the
following lower bound is the useful one.

\begin{lemma}\label{lem:valuation-laurent-estimate}
Let $v$ be a rational valuation on $\E=\K(\lambda)$, and fix
a finite set $\mathcal C\subset\E$ containing a nonzero element.
There exists $b\ge0$, depending only on $v$ and $\mathcal C$,
such that every nonzero Laurent sum
\[
z=\sum_{m\in F}c_m u^m,\qquad
F\subset\Z^d\text{ finite},\qquad c_m\in\mathcal C\setminus\{0\},
\]
satisfies
\[
v(z)\ge-b-\kappa_v M,\qquad
M=\max_{m\in F}\|m\|_\infty,\qquad
\kappa_v=\sum_{s=1}^d|v(u_s)|.
\]
\end{lemma}

\begin{proof}
Take $b=\max(\{0\}\cup\{-v(c):c\in\mathcal C\setminus\{0\}\})$.
Then
\[
v(z)\ge\min_{m\in F}
\left(v(c_m)+\sum_{s=1}^d m_s v(u_s)\right)
\ge-b-M\sum_{s=1}^d|v(u_s)|.
\]
\end{proof}

We can now prove quantitative versions of
Theorems~\ref{thm:weakstrong} and \ref{thm:diffusive_general_qudits}. First we consider the case when the qudit dimension $Q$ is prime.

\begin{theorem}
\label{thm:quantitative-hamming-growth}
Let $p$ be prime, $d\ge1$, and
$\R=\F_p[u_1^{\pm1},\ldots,u_d^{\pm1}]$.
If $L\in\GL(D,\R)$ is strongly diffusive, equivalently
soliton-free, there is a constant $c_L>0$, depending only on $L$,
such that for every $0\ne q\in\R^D$ there is $C_{L,q}\ge0$ with
\begin{equation}\label{eq:quantitative-hamming-growth}
|L^nq|\ge c_L\log(n+1)-C_{L,q}\qquad(n\ge0).
\end{equation}
Here $\log$ is the natural logarithm. In particular,
$|L^nq|\ge(c_L/2)\log(n+1)$ for all sufficiently large $n$,
with a threshold that may depend on $q$.
\end{theorem}

\begin{proof}
The beginning of the argument is parallel to the proof for classical
algebraic Floquet systems in
\cite[Lemma~5.3 and the proof of Theorem~3.3]{kapustin2026thermalizationmanybodyclassicalfloquet}:
we use primary decomposition over the fraction field and clear
denominators to obtain finitely many fixed Laurent-polynomial
maps controlling the orbit. The final growth estimates use Lemma \ref{lem:quantilemma} and Lemma \ref{lem:valuation-laurent-estimate}, in place of the
complex-analytic expansion argument used there.

Put $\K=\F_p(u_1,\ldots,u_d)$ and $V=\K^D$. Factor
\[
 \chi_L(T)=\prod_{i=1}^s f_i(T)^{e_i}
\]
into distinct monic irreducible factors over $\K$. Primary
decomposition gives
\[
 V=\bigoplus_{i=1}^s V_i,
 \qquad V_i=\ker f_i(L)^{e_i},
\]
with $\K$-linear projections $\pi_i$ commuting with $L$.
Set
\[
 \E_i=\K[T]/(f_i),\qquad \lambda_i=T\bmod f_i,
 \qquad r_i=\deg f_i\le D.
\]
As in Lemma~\ref{lemma}, Gauss's lemma and invertibility of $L$
give $f_i\in \R[T]$ and
\[
 a_i:=\Norm_{\E_i/\K}(\lambda_i)=(-1)^{r_i}f_i(0)
 =c_i u^{\mu_i},\qquad c_i\in\F_p^\times,\quad \mu_i\in\Z^d.
\]

The subspace $U_i=\ker f_i(L)\subset V$ is an $\E_i$-vector space, with
$P(\lambda_i)$ acting as $P(L)$. Fix an $\E_i$-basis of $U_i$ and
let $\ell_{ia}:U_i\to \E_i$, $1\le a\le\dim_{\E_i}U_i$, be its
coordinate maps. They satisfy
$\ell_{ia}(Lx)=\lambda_i\ell_{ia}(x)$ for $x\in U_i$.
Extend each to a $\K$-linear map $\widetilde\ell_{ia}:V\to \E_i$.
For every $1\le h\le e_i$, clear denominators in the power basis
of $\E_i$ to obtain
\[
 S_{iha}=d_{iha}\widetilde\ell_{ia}f_i(L)^{h-1}\pi_i
       \in\operatorname{Mat}(r_i\times D,\R),
 \qquad 0\ne d_{iha}\in \R.
\]
This is a finite family depending only on $L$.

Now fix a nonzero $q\in\R^D$. Choose $i$ with $\pi_iq\ne0$, and let $h$ be
the least positive integer with $f_i(L)^h\pi_iq=0$.
Then
\[
 w=f_i(L)^{h-1}\pi_iq\in U_i\setminus\{0\}.
\]
Choose $a$ with $\ell_{ia}(w)\ne0$, and put $S=S_{iha}$.
Since $f_i(L)$ and $\pi_i$ commute with $L$, and $L^nw\in U_i$,
\[
 SL^nq=d_{iha}\ell_{ia}(L^nw)=\lambda_i^n\eta,
 \qquad \eta=Sq\in\OO_i\setminus\{0\},
 \qquad \OO_i=\R[\lambda_i].
\]
For a Laurent-polynomial matrix $B$, the support inclusion for multiplication
by $B$ gives $|B x|\le |B||x|$. Consequently,
\begin{equation}\label{eq:bound1}
    |SL^nq|\le s_L|L^nq|,
 \qquad s_L:=\max_{i,h,a} |S_{iha}|\ge1,
\end{equation}
where $s_L$ is independent of $q$.

Suppress the index $i$ from now on, and write $a=c u^\mu$ for the norm of $\lambda$.
We want to combine the bound (\ref{eq:bound1})  with Lemma \ref{lem:quantilemma}. We cannot directly apply the lemma to lower-bound $|\lambda^n\eta|=|SL^nq|$ because $\Norm_{\E/\K}(\lambda^n\eta)$ depends on $n$. Instead, as in the proof of Theorem \ref{thm:weakstrong}, we exploit the fact that multiplication by a nonzero scalar and a Laurent monomial preserves Hamming weight. Write $n=rt+j$, $0\le j<r$ and let $\xi=a^{-1}\lambda^r$, so that 
$\Norm_{\E/\K}(\xi)=1$. Let 
$$
 z_{t,j}=\xi^t\lambda^j\eta
       =a^{-t}SL^nq\in\OO\setminus\{0\}.
$$
Then $|z_{t,j}|=|SL^nq|$ and thus for all $j\in \{0,\ldots,r-1\}$ we have 
\begin{equation}
    |z_{t,j}|\leq s_L|L^nq|.
\end{equation}
On the other hand, for each $j$ the algebraic field norm of $z_{t,j}$ is $t$-independent:
$$
\Delta_j:=\Norm_{\E/\K}(z_{t,j})=a^j\Norm_{\E/\K}(\eta)\ne 0.
$$
Applying the inequality \eqref{eq:quantitative-fixed-norm} to these finitely many
norms, and taking the maximum of the corresponding constants,
gives $H_q\ge1$ such that
\begin{equation}\label{eq:bound2}
 M_{t,j}:=\max_{m\in\supp z_{t,j}}
              \|m\|_\infty
 \le 2H_q(4r)^{s_L|L^n q|-1}.
\end{equation}

To complete the argument we need to lower-bound $M_{t,j}$ as a function of $t$. Here we use Lemma \ref{lem:valuation-laurent-estimate} with $\mathcal C=\operatorname{span}_{\F_p}\{1,\lambda,\ldots,\lambda^{r-1}\}$, applied to the valuation of Corollary \ref{cor:valuationonE} with $v(\xi)=-1$. Set
\[
\kappa_v:=\sum_{s=1}^d |v(u_s)|.
\]
The lemma gives
$$
v(z_{t,j})\geq -b-\kappa_v M_{t,j}
$$
where $b\geq 0$ can be chosen to be independent of $t$ and $j$. On the other hand,
$$
v(z_{t,j})=-t+v(\lambda^j\eta),
$$
so, with $e_q=\max_{0\le j<r}|v(\lambda^j\eta)|$,
\[
t\le b+e_q+\kappa_v M_{t,j}
\le b+e_q+2\kappa_v H_q(4r)^{s_L|L^nq|-1}.
\]
Consequently there is $A_{L,q}\ge1$, independent of $n$, such that
\[
n+1\le r(t+1)\le A_{L,q}(4r)^{s_L|L^nq|}
\le A_{L,q}(4D)^{s_L|L^nq|}.
\]
Taking logarithms proves the assertion with
\[
c_L=\frac{1}{s_L\log(4D)},\qquad
C_{L,q}=c_L\log A_{L,q}.
\]
The finite family of extraction matrices, and hence $s_L$ and
$c_L$, depend only on $L$.
\end{proof}

The case of general qudit dimension $Q$ is easily reduced to that of prime dimension.

\begin{theorem}
\label{thm:quantitative-general-qudits}
Let $Q\ge2$, $d\ge1$, and
$$
\R_Q=(\Z/Q\Z)[u_1^{\pm1},\ldots,u_d^{\pm1}].
$$
If $L\in\GL(D,\R_Q)$ is strongly diffusive, equivalently
soliton-free, then there is $c_L>0$, independent of the initial
configuration, such that every $0\ne q\in \R_Q^D$ satisfies
$$
|L^nq|\ge c_L\log(n+1)-C_{L,q}\qquad(n\ge0)
$$
for some $C_{L,q}\ge0$. One may take
$$
c_L=\min_{p\mid Q}c_{L\bmod p},
$$
where the minimum is over the prime divisors of $Q$ and the
constants on the right are supplied by
Theorem~\ref{thm:quantitative-hamming-growth}.
In particular, this bound applies to aperiodic
translationally-invariant Clifford QCAs with arbitrary spatial and
qudit dimensions, with $D=2N$ for $N$ qudits per site.
\end{theorem}

\begin{proof}
By Theorem~\ref{thm:diffusive_general_qudits}, the reduction
$L\bmod p$ is strongly diffusive for every prime divisor $p$ of $Q$.
First suppose $Q=p^e$ and write $\overline L=L\bmod p$.
The map
\[
\iota:\R_p^D\longrightarrow \R_{p^e}^D,\qquad
\iota(\overline x)=p^{e-1}x,
\]
where $x$ is any lift, is injective, preserves support, and
satisfies $L\iota=\iota\overline L$.
For $0\ne q\in \R_{p^e}^D$, choose the largest $a<e$ with
$q\in p^a \R_{p^e}^D$. Then
\[
0\ne w=p^{e-1-a}q\in\operatorname{im}\iota.
\]
Let $\overline w=\iota^{-1}(w)$. Scalar multiplication cannot
increase support, so
\[
|L^nq|\ge|L^nw|=|\overline L^{\,n}\overline w|
\ge c_{\overline L}\log(n+1)-C_{\overline L,\overline w}.
\]
This proves the prime-power case with no additional loss in the
coefficient of the logarithm.

For $Q=\prod_\alpha p_\alpha^{e_\alpha}$, the Chinese remainder
theorem decomposes $\R_Q$, the matrix $L$, and the configuration
$q$ into their prime-power components. Choose a nonzero component
$q_\alpha$. The support of $L^nq$ contains that of
$L_\alpha^n q_\alpha$, so the prime-power estimate for this
component proves the assertion with
$c_L=\min_{p\mid Q}c_{L\bmod p}$.
\end{proof}

\section{Thermalization}\label{sec:thermalization}

In this section we discuss which types of initial states are thermalized by any strongly diffusive Clifford QCA. A sufficient condition is that Pauli expectations in the initial state decay uniformly with Hamming weight. Indeed, by strong diffusivity, the weight of every nontrivial Pauli monomial tends to infinity under the evolution, so its expectation tends to zero. Since every local observable has a finite Pauli expansion, the evolved state weakly converges to the infinite-temperature state. We first show that a KMS state has this decay property under mild conditions on the Hamiltonian (the same  conditions which are typically imposed to ensure that the Hamiltonian generates a  continuous-time dynamics). For commuting finite-range interactions, the decay is exponential in the weight, and the logarithmic lower bound of Section \ref{sec:quantitative-growth} gives a power-law bound on the approach to equilibrium. We then show that spatially independent preparation noise also causes  exponential decay in the Hamming weight if the noise uniformly contracts all nontrivial one-site Pauli monomials.


\subsection{Thermalization of KMS states} \label{sectionKMS}

Recall that $\SAql$ is a quasilocal algebra on $\Z^d$ with $N$ qudits of dimension $Q$ at each lattice site. Let $\tau=(\tau_t)_{t\in\r}$ be a strongly continuous group
of $*$-automorphisms of $\SAql$. We use the convention
$\tau_t(A)=e^{itH}Ae^{-itH}$ in finite volume and write $\beta>0$
for the inverse temperature. The KMS property at a positive inverse temperature $\beta$ states that for any $A,B\in\SAql$ the expectation $\omega(\tau_t(B)A)$ admits a continuous extension into the strip $-\beta\leq\im t\leq0$ which is analytic in the interior and satisfies
\begin{equation}
  \omega\bigl(\tau_{-i\beta}(B)A\bigr)=\omega(AB),
  \qquad A,B\in\SAql.
\end{equation}
It is not assumed that $\tau_{-i\beta}(B)$ makes sense as a quasilocal observable \cite{BratteliRobinson2}.

In a $\beta$-KMS state, the correlation function $t\mapsto\omega(\tau_t(D)A)$ extends to $t-i\beta$, where its value is $\omega(A\tau_t(D))$. When $D$ is entirely analytic for $\tau$, we can write this at $t=0$ as the following
\begin{equation}\label{eq:kms-weight-shift}
  \omega\bigl(\tau_{-i\beta}(D)A\bigr)=\omega(AD),
\end{equation}
with $A\in \SAql$ (see \cite[Proposition 5.3.7]{BratteliRobinson2}).

Our goal is to show that the expectation value $\omega(P_q)$ is small for large $|q|$. Before giving a rigorous argument, let us explain the intuitive idea of the proof. Assume that $\tau_{-i\beta}$ exists as an automorphism of $\SAql$, thus there exists $C>0$ such that $\|\tau_{-i\beta}(A)\|\leq C\|A\|$ for any $A\in\SAql$. Set $Q=2$ and $N=1$ for simplicity, so that $X_j$ and $Z_j$ are ordinary Pauli matrices. They implement $\pi$-rotations in the plane orthogonal to $x$ and $z$ axis, respectively. We refer to the automorphisms implemented by $X_j$ and $Z_j$ as spin flips at site $j$. For any $j\in\supp q$ there exists a spin flip which flips the sign of $P_q$, i.e. one can choose $U_j\in \{X_j,Z_j\}$ such that $U_j^* P_q U_j=-P_q$. The first observation is that for any $j\in\supp q$ there exists a quasilocal observable $B_j$ with zero expectation value which measures the result of applying the chosen spin flip at site $j$, i.e. $\omega(B_j A)=\frac12(\omega(A)-\omega(U_j^*A U_j))$ for any $A\in\SAql$. This observable is 
$$
B_j=\frac12(1-\tau_{-i\beta}(U_j) U_j^*), 
$$
and the desired properties of $B_j$ follow from the KMS identity. By assumption, $B_j$ is uniformly bounded and localized near $j$. In particular, since $P_q$ is odd under all these spin flips, we have $\omega(B_j P_q)=\omega(P_q)$. Thus, we only need to show that $\omega(B_j P_q)$ is small. 

The second observation is that $\omega(B_j P_q)$ is the GNS scalar product $\langle A, B\rangle=\omega(A^*B)$ of $B_j^*$ and $P_q$. Since $P_q^* P_q=1$, the vector in the GNS Hilbert space corresponding to $P_q$ is a unit vector. The vectors corresponding to $B_j$ are not unit vectors, but they are bounded in norm. Also, $B_j$ and $B_{j'}$ are almost orthogonal with respect to the GNS inner product when $j$ and $j'$ are far apart. Indeed, $B_{j'}$ is approximately localized near $j'$ and thus is not very sensitive to a spin flip at $j$, hence $\omega(B_j B_{j'}^*)$ is small. 

Third, when $|q|$ is large, there are many well-separated values of $j$, giving many almost orthogonal vectors in the GNS Hilbert space, with the unit vector corresponding to $P_q$ having the same projection on any one of them. It is geometrically obvious (and is implied by the Cauchy-Schwarz inequality) that this projection must be small. Thus $\omega(P_q)$ is also small.

With obvious modifications, the argument also applies for $Q> 2$. The real bottleneck is the assumption that $\tau_{-i\beta}(U_j)$ exists and has the desired spatial uniformity. This is indeed so if $d=1$ and the interaction corresponding to $H$ is uniformly bounded and has finite range \cite[Theorem~2.3 and Section~2.2.1]{PGPH}. For $d>1$ and with the same assumptions on the interaction, it is true if $\beta$ is sufficiently small, see \cite[Theorem~6.2.4]{BratteliRobinson2} and the discussion preceding Theorem~2.1 in \cite{pérezgarcía2020localityestimescomplextime}. But it is possible to do better and remove the restriction to small $\beta$ or finite-range interactions by noting that the one-parameter group of automorphisms $\tau_t$ has a dense subspace of analytic elements in $\SAql$ (see Prop. 2.5.22 in \cite{BratteliRobinson1}). Consequently, even if the observables $B_j$ do not exist, one can construct observables $B_{j,a}$ depending on a parameter $a>0$ which for large $a$ have almost the same properties as the non-existent $B_j$. Then one can use essentially the same argument to upper-bound $|\omega(P_q)|$ by a quantity which is small for large $q$ and large $a$. 

Now we implement this strategy. Let $B_R(j)$ be the lattice ball of radius $R$ centered at $j$, and let $v_d(R)$ be the number of lattice points in $B_R(0)$. 

\begin{theorem}
\label{thm:kms-pauli-weight}
Let $\tau$ be the strongly continuous infinite-volume dynamics generated
by a self-adjoint interaction $\Phi$ on a system of qudits on  $\Z^d$, with a 
uniformly bounded interaction, 
\begin{equation}
  J_\Phi:=\sup_{j\in\Z^d}\sum_{X\ni j}\norm{\Phi(X)}<\infty.
  \label{eq:kms-weight-interaction-strength}
\end{equation}
Let $E_{j,R}:\SAql\to\SA_{B_R(j)}$ be the conditional expectation
obtained by taking the normalized trace outside $B_R(j)$.
Assume that for every $T<\infty$,
\begin{equation}
  \ell_T(R):=
  \sup_{\substack{j\in\Z^d,\ A\in\SA_{\{j\}}\,,\ \norm{A}\leq1\\
                   |t|\leq T}}
  \norm{\tau_t(A)-E_{j,R}\tau_t(A)}
  \xrightarrow[R\to\infty]{}0.
  \label{eq:kms-weight-locality}
\end{equation}
That is, $\tau_t$ is uniformly quasilocal on any bounded time interval.
Then, for every $0<\beta<\infty$, the expectation of a Pauli monomial
in a $\beta$-KMS state tends to zero as its Hamming weight tends to
infinity:
\[
  \lim_{m\to\infty}\ \sup_{q:\,|q|\geq m}|\omega(P_q)|=0,
\]
uniformly over all $\beta$-KMS states $\omega$ of $\tau$.
Neither the interaction nor the KMS states are required to be
translationally invariant.
\end{theorem}

\begin{proof}
First, we strengthen Prop. 2.5.22 in \cite{BratteliRobinson1} by showing that one can approximate any single-site Pauli observable arbitrarily well by a quasilocal observable $V_{j,a}$ which is analytic with respect to $\tau_t$, uniformly bounded, and is localized near $j$ uniformly in $j$. Moreover $\tau_{-i\beta}(V_{j,a})$ is also uniformly bounded and uniformly localized. For
$U_j\in\{X_j^\mu,Z_j^\mu:1\leq\mu\leq N\}$ and $a>0$, set
\[
  g_a(t)=\sqrt{\frac a\pi}\,e^{-at^2},
  \qquad
  V_{j,a}=\int_{\r}g_a(t)\tau_t(U_j)\,dt.
\]
The generator acts on local observables by
$\delta(A)=i\sum_X[\Phi(X),A]$. Thus
$\norm{\delta(U_j)}\leq2J_\Phi$ and
$\norm{\tau_t(U_j)-U_j}\leq2J_\Phi|t|$, giving
\begin{equation}
  \norm{V_{j,a}}\leq1,
  \qquad
  \norm{V_{j,a}-U_j}\leq\eta_a,
  \qquad
  \eta_a:=\frac{2J_\Phi}{\sqrt{\pi a}}\xrightarrow[a\to\infty]{}0.
  \label{eq:kms-weight-analytic-approximation}
\end{equation}
Gaussian smearing makes $V_{j,a}$ entire analytic. Indeed, the
norm-convergent integral
\[
  \tau_z(V_{j,a})=
  \sqrt{\frac a\pi}\int_{\r}e^{-a(t-z)^2}\tau_t(U_j)\,dt
\]
is entire in $z$ and agrees with the real-time orbit for $z\in\r$.
In particular, writing
\[
  T_{j,a}:=\tau_{-i\beta}(V_{j,a}),
  \qquad C_a:=e^{a\beta^2},
\]
we have $\norm{T_{j,a}}\leq C_a$.

For fixed $a$, both $V_{j,a}$ and $T_{j,a}$ are uniformly localized
near $j$. To see this, define
\[
  \eps_a(R):=\inf_{T>0}\left\{
      \ell_T(R)+2\int_{|t|>T}g_a(t)\,dt\right\}.
\]
The locality assumption implies $\eps_a(R)\to0$ as $R\to\infty$:
first make the Gaussian tail small by choosing $T$, and then make
$\ell_T(R)$ small by choosing $R$. Splitting the smearing integrals
at $|t|=T$, using contractivity of $E_{j,R}$ and
$|e^{-a(t+i\beta)^2}|=e^{a\beta^2}e^{-at^2}$, gives
\begin{equation}
  \norm{V_{j,a}-E_{j,R}V_{j,a}}\leq\eps_a(R),
  \qquad
  \norm{T_{j,a}-E_{j,R}T_{j,a}}\leq C_a\eps_a(R).
  \label{eq:kms-weight-smeared-locality}
\end{equation}
Thus only real-time locality has been used; the original $U_j$
need not admit imaginary-time evolution to $-i\beta$.

Now fix $q\ne0$, write $\Gamma=\supp q$ and $m=|q|$, and choose
one Pauli operator $U_j$ at each $j\in\Gamma$ as follows. Choose
$\mu$ with $(x_j^\mu,z_j^\mu)\ne(0,0)$. If $z_j^\mu\ne0$, take
$U_j=X_j^\mu$ and $\xi_j=\zeta^{z_j^\mu}$; otherwise take
$U_j=Z_j^\mu$ and $\xi_j=\zeta^{-x_j^\mu}$.
Then $U_j^*P_qU_j=\xi_jP_q$, where $\xi_j\ne1$ is a $Q^{\rm th}$ root of unity. Put
$$
  \delta_Q=2\sin(\pi/Q),
  \qquad
  B_{j,a}=\frac{U_j^*V_{j,a}-T_{j,a}U_j^*}{1-\xi_j},
  \qquad
  M_a=\frac{1+C_a}{\delta_Q}.
$$
Since $|1-\xi_j|\geq\delta_Q$, we have $\norm{B_{j,a}}\leq M_a$.
Applying the KMS identity \eqref{eq:kms-weight-shift} with
$D=V_{j,a}$ and $U_j^*A$ in place of $A$ gives the exact identity
\begin{equation}
  \omega(B_{j,a}A)
  =\frac{\omega\bigl(U_j^*[V_{j,a},A]\bigr)}{1-\xi_j},
  \qquad A\in\SAql.
  \label{eq:kms-weight-response}
\end{equation}
In particular, $\omega(B_{j,a})=0$. Replacing $V_{j,a}$ by $U_j$
on the right-hand side would give
$(\omega(A)-\omega(U_j^*AU_j))/(1-\xi_j)$. Therefore
\begin{equation}
  |\omega(B_{j,a}P_q)-\omega(P_q)|
  \leq\frac{2\eta_a}{\delta_Q}.
  \label{eq:kms-weight-approximate-response}
\end{equation}

It remains to show that the $B_{j,a}$ at distant sites are almost
orthogonal in the state $\omega$. Write
\[
  V_{j,a,R}=E_{j,R}V_{j,a},\qquad
  T_{j,a,R}=E_{j,R}T_{j,a},\qquad
  B_{j,a,R}=\frac{U_j^*V_{j,a,R}-T_{j,a,R}U_j^*}{1-\xi_j}.
\]
These observables are supported in $B_R(j)$, and
\[
  \norm{V_{j,a,R}}\leq1,
  \qquad
  \norm{B_{j,a}-B_{j,a,R}}\leq M_a\eps_a(R).
\]
If $\dist(i,j)>2R$, then $[V_{i,a,R},B_{j,a,R}^*]=0$, so
\begin{align*}
  \norm{[V_{i,a},B_{j,a}^*]}
  &\leq 2\norm{V_{i,a}-V_{i,a,R}}\norm{B_{j,a}}
       +2\norm{V_{i,a,R}}\norm{B_{j,a}-B_{j,a,R}}\\
  &\leq4M_a\eps_a(R).
\end{align*}
Using \eqref{eq:kms-weight-response}, we conclude that
\[
  |\omega(B_{i,a}B_{j,a}^*)|
  \leq\frac{4M_a\eps_a(R)}{\delta_Q}
  \qquad\text{if }\dist(i,j)>2R.
\]
For the remaining pairs, the bound $M_a^2$ suffices.

Finally, average over the support:
$\overline B_a=m^{-1}\sum_{j\in\Gamma}B_{j,a}$.
By \eqref{eq:kms-weight-approximate-response} and Cauchy--Schwarz,
\[
  |\omega(P_q)|
  \leq\frac{2\eta_a}{\delta_Q}
       +|\omega(\overline B_aP_q)|
  \leq\frac{2\eta_a}{\delta_Q}
       +\sqrt{\omega(\overline B_a\overline B_a^*)},
\]
where we used $P_q^*P_q=1$. At most $m v_d(2R)$ ordered pairs
of sites in $\Gamma$ have distance at most $2R$. Hence, for every
$a>0$ and every integer $R\geq0$,
\begin{equation}
  |\omega(P_q)|
  \leq\frac{2\eta_a}{\delta_Q}
  +\left(
      \frac{M_a^2v_d(2R)}{|q|}
      +\frac{4M_a\eps_a(R)}{\delta_Q}
    \right)^{1/2}.
  \label{eq:kms-weight-bound}
\end{equation}
Take first $|q|\to\infty$ with $a,R$ fixed, then $R\to\infty$
with $a$ fixed, and finally $a\to\infty$. This proves the claimed
decay. Every estimate is independent of the KMS state. In particular,
the growth of $C_a$ with $a$ causes no difficulty, since the spatial
limit is taken before the analytic approximation is improved.
\end{proof}

\begin{corollary}[Thermalization]
\label{cor:kms-weight-thermalization}
Under the hypotheses of Theorem~\ref{thm:kms-pauli-weight}, for every
$0<\beta<\infty$, every $\beta$-KMS state is thermalized by every
strongly diffusive Clifford QCA $\alpha$:
\[
  \lim_{n\to\infty}\omega\bigl(\alpha^n(A)\bigr)
  =\omega_\infty(A),\qquad A\in\SAql.
\]
For each fixed $A$, the convergence is uniform over the $\beta$-KMS
states of $\tau$.
\end{corollary}

\begin{proof}
For $q\ne0$, the Clifford evolution satisfies
$\alpha^n(P_q)=\chi_n(q)P_{L^nq}$ with $|\chi_n(q)|=1$.
Since $|L^nq|\to\infty$, Theorem~\ref{thm:kms-pauli-weight} gives
$\omega(\alpha^n(P_q))\to0=\omega_\infty(P_q)$ uniformly over
the KMS states. The result follows on $\SA$ by the finite Pauli
expansion, and on $\SAql$ by norm density and isometry of $\alpha$.
\end{proof}

The real-time locality assumption \eqref{eq:kms-weight-locality}
holds for a wide class of interactions. A standard sufficient
condition is a finite interaction norm
\begin{equation}
  \norm{\Phi}_F:=
  \sup_{x,y\in\Z^d}\frac{1}{F(\dist(x,y))}
  \sum_{X\ni x,y}\norm{\Phi(X)}<\infty,
  \label{eq:kms-weight-F-norm}
\end{equation}
where $x=y$ is included and $F:[0,\infty)\to(0,\infty)$ is
nonincreasing, with
\[
  \sup_x\sum_y F(\dist(x,y))<\infty,
  \qquad
  \sup_{x,y}\frac{\sum_zF(\dist(x,z))F(\dist(z,y))}
                       {F(\dist(x,y))}<\infty.
\]
The Lieb--Robinson bound and its conversion to local approximations
give
\[
  \ell_T(R)\leq C(e^{vT}-1)
       \sum_{x\notin B_R(0)}F(\dist(0,x))
  \xrightarrow[R\to\infty]{}0.
\]
Here $C,v$ are independent of the site. See
\cite[Theorems~3.1 and~3.5, Corollary~4.4]{NachtergaeleSimsYoung2019}.
Taking $x=y$ in \eqref{eq:kms-weight-F-norm} also gives
$J_\Phi\leq F(0)\norm{\Phi}_F$.

For example, one can take $F(r)=(1+r)^{-p}$ with $p>d$, which includes two-body interactions satisfying $\norm{\Phi(\{x,y\})}\leq C_0(1+\dist(x,y))^{-p}$, together with uniformly bounded on-site terms. Polynomially decaying
interactions and existence of their infinite-volume dynamics are treated in \cite{NachtergaeleOgataSims2006}.
The choices $F(r)=e^{-c r^s}(1+r)^{-p}$, with $c>0$ and
$0<s\leq1$, also satisfy the stated conditions; see
\cite[Sections~8.1--8.2]{NachtergaeleSimsYoung2019}.
In particular, every finite-range interaction with $J_\Phi<\infty$
has finite $F$-norm for these choices. Thus uniformly bounded
finite-range interactions, and interactions satisfying the above
exponential, stretched-exponential, or summable polynomial bounds,
obey the theorem in every dimension and at every positive temperature.
No translational invariance of $\omega$ or the Hamiltonian is needed.

All states and dynamical limits in these statements are in infinite
volume. The Hamiltonian dynamics $\tau$ specifies the initial KMS
states and is distinct from the subsequent Clifford dynamics $\alpha$.

For commuting finite-range interactions, applying the KMS identity
successively at separated sites gives the stronger conclusion of
exponential decay of $\omega(P_q)$ in the Hamming weight at every finite positive $\beta$.

\begin{proposition}
\label{commutingkms}
Let $\Phi$ be a self-adjoint interaction for a system of qudits on $\Z^d$ such that $\Phi(X)=0$ if $\operatorname{diam}(X)>r_0$ and
$J_\Phi:=\sup_{x\in\Z^d}\sum_{X\ni x}\norm{\Phi(X)}<\infty$.
Suppose that for all finite $X,Y\subset\Z^d$
\begin{align*}
    [\Phi(X),\Phi(Y)]=0.
\end{align*}
Then, for every $0<\beta<\infty$, every $\beta$-KMS state $\omega$, and every nonzero $q\in \R_Q^{2N}$,
$$|\omega(P_q)|\leq \tanh(\beta J_\Phi)^{|q|/v_d(r_0)}.$$
\end{proposition}

\begin{proof}
Fix $i\in\supp q$ and choose a qudit $\mu$ at $i$ with $(x_i^\mu,z_i^\mu)\neq(0,0)$. Take $U_i=X_i^\mu$ if $z_i^\mu\neq0$ and
$U_i=Z_i^\mu$ otherwise. Then $U_i^*P_qU_i=\xi_iP_q$ for some $\xi_i\neq1$, as in the proof of Theorem \ref{thm:kms-pauli-weight}. Let $H_i=\sum_{X\ni i}\Phi(X)$. Since every interaction term avoiding $i$ commutes with $U_i$ and $H_i$, we have $\tau_{-i\beta}(U_i)=e^{\beta H_i}U_i e^{-\beta H_i}$. The KMS identity \eqref{eq:kms-weight-shift} therefore gives
$$\omega(e^{\beta H_i}U_i^* A U_i)=\omega\bigl(\tau_{-i\beta}(U_i)e^{\beta H_i}U_i^* A\bigr) =\omega(e^{\beta H_i}A).$$
If $U_i^* A U_i=\xi_i A$, then $\omega(e^{\beta H_i}A)=0$ because $\xi_i\neq 1$, so we may insert $I-ae^{\beta H_i}=:D_i$ to the left of $A$ without changing its expectation for any $a\in\mathbb{R}$. We choose $a$ to minimize the bound on $\|D_i\|$ supplied by $\|H_i\|\le J_\Phi$. The eigenvalues of $e^{\beta H_i}$ lie in $[e^{-\beta J_\Phi},e^{\beta J_\Phi}]$, so it suffices to minimize the maximum of $|1-at|$ on this interval. This gives $a=2/(e^{\beta J_\Phi}+e^{-\beta J_\Phi})=1/\cosh(\beta J_\Phi)$ and thus a bound $\|D_i\|\le\tanh(\beta J_\Phi)$ per selected site.

To iterate this estimate, one can choose a maximal subset $S\subseteq\supp q$ whose sites are pairwise at distance greater than $r_0$. For distinct $i,j\in S$, $H_i$ acts trivially at $j$, so $D_i$ commutes with $U_j$. Thus inserting $D_i$ preserves the relation $U_j^* A U_j=\xi_j A$ at all remaining sites of $S$, since $U_j^*(D_iA)U_j=D_i(U_j^*AU_j)=\xi_jD_iA$. Starting with $A=P_q$ and applying the one-site identity successively gives
$$|\omega(P_q)|=\left|\omega\!\left(\left[\prod_{i\in S}D_i\right]P_q\right)\right|\le \bigl[\tanh(\beta J_\Phi)\bigr]^{|S|}.$$
By maximality, the balls $B_{r_0}(i)$ with $i\in S$ cover $\supp{q}$. Hence $|S|\ge |q|/v_d(r_0)$, which proves the bound. 

\end{proof}

\begin{corollary}
\label{commutingkmspowerlaw}
Let $\alpha$ be a strongly diffusive translationally-invariant Clifford QCA on $\Z^d$ with corresponding matrix $L$. Let $\Phi$ be a commuting interaction as in Proposition \ref{commutingkms}, with range bound $r_0$ and $J_\Phi>0$. For every $0<\beta<\infty$, every finite $S\subset\Z^d$, and every $A\in\SA_S$, there exists $C_{A,\beta}<\infty$ such that
$$ |\omega(\alpha^n(A))-\omega_\infty(A)| \le C_{A,\beta}(n+1)^{-\eta_\beta}, \qquad n\ge 0,$$
uniformly over all $\beta$-KMS states $\omega$ of $\Phi$, where
$$\eta_\beta=\frac{c_L}{v_d(r_0)}\log\coth(\beta J_\Phi)>0$$
and $c_L$ is the constant from Theorem \ref{thm:quantitative-general-qudits}.
\end{corollary}

\begin{proof}
Set $\lambda_\beta=[\tanh(\beta J_\Phi)]^{1/v_d(r_0)}$. For every nonidentity Pauli monomial $P_q$, Proposition \ref{commutingkms} and Theorem \ref{thm:quantitative-general-qudits} give $$ |\omega(\alpha^n(P_q))| \le \lambda_\beta^{|L^nq|} \le \lambda_\beta^{-C_{L,q}}(n+1)^{-\eta_\beta},$$
since $\eta_\beta=c_L\log(1/\lambda_\beta)$. In the finite Pauli expansion of $A$, the identity term contributes $\omega_\infty(A)$. Summing the bounds for the remaining terms proves the claim.

\end{proof}

Above we assumed that $\beta$ is positive, but the results apply for all finite $\beta$. Reversing the sign of $\beta$ is the same as reversing the sign of $\Phi$, and nothing in the above arguments depends on the sign of $\Phi$.

\subsection{Thermalization of noisy states}

We describe spatially independent preparation noise by unital completely positive maps $\mathcal{E}_j:\SA_{\{j\}}\to\SA_{\{j\}}$ in the Heisenberg picture. On each finite region $\Gamma$, set $\mathcal{E}\big|_{\mathscr{A}_\Gamma}=\bigotimes_{j\in\Gamma}\mathcal{E}_j$. Since each $\mathcal{E}_j$ is unital, these maps agree on observables supported in smaller regions and thus define a unital completely positive map $\mathcal{E}$ on $\mathscr{A}$.  If the initial state is $\omega$, the prepared state is $\omega\circ\mathcal{E}$.

\begin{theorem}[Noisy initial states]
\label{noisyinitial}
Suppose that the noise strictly contracts every nonidentity one-site Pauli monomial, uniformly in the site:
\begin{equation}\label{noisecontraction}
\kappa:=\sup_j\max_\mathscr{P}\|\mathcal{E}_j(\mathscr{P})\|<1,
\end{equation}
where $\mathscr{P}$ ranges over the $Q^{2N}-1$ nonidentity elements of the Pauli basis at site $j$. Then for every state $\omega$ and every $q\neq 0$,
$$|(\omega\circ\mathcal{E})(P_q)|\leq\kappa^{|q|}.$$
Consequently, every strongly diffusive Clifford QCA $\alpha$ thermalizes $\omega\circ\mathcal{E}$ for every state $\omega$.
\end{theorem}

\begin{proof}
Write $P_q$ as the tensor product of its nonidentity one-site factors $\mathscr{P}_j$. Multiplicativity of the operator norm under tensor products gives
$$|(\omega\circ\mathcal{E})(P_q)| \le\|\mathcal{E}(P_q)\|=\prod_{j\in\supp q}\|\mathcal{E}_j(\mathscr{P}_j)\| \le\kappa^{|q|}.$$
Strong diffusivity and $|\chi_n(q)|=1$ give
$$|(\omega\circ\mathcal E)(\alpha^n(P_q))| = |(\omega\circ\mathcal E)(P_{L^nq})| \le \kappa^{|L^nq|}\longrightarrow 0.$$
The state $\omega\circ\mathcal{E}$ is therefore thermalized by $\alpha$.
\end{proof}

Theorem \ref{noisyinitial} also applies to the $P$-generic product states considered in Ref. \cite{kapustin2026chaosthermalization}. Indeed, a product state $\otimes_j\omega_j$ can be prepared from any state by taking $\mathcal{E}_j(A)=\omega_j(A)\mathbf{1}$. For these channels, eq. (\ref{noisecontraction}) is precisely the requirement that the nonidentity on-site Pauli expectations be uniformly bounded in magnitude by a constant less than one, which is equivalent to the product state being $P$-generic. Ref. \cite{kapustin2026chaosthermalization} also showed that, under a stronger bound on these expectations, exponential decay with weight persists after applying a general QCA to the product state.

The simplest application of the theorem is the case of a depolarizing noise, in the sense of Section 8.3.4 of Ref. \cite{Nielsen_2010}, where independently at each site the state of the site is replaced by the maximally mixed state with some probability $\eps$. Any Pauli monomial acting nontrivially on a replaced site has expectation zero, so the expectation of a Pauli monomial survives only if none of the $|q|$ sites in its support has been erased, with probability $(1-\eps)^{|q|}$. Thus, $(\omega\circ\mathcal{E})(P_q)=(1-\eps)^{|q|}\omega(P_q)$ for every state $\omega$. Equivalently, $\mathcal{E}_j(\mathscr{P})=(1-\eps)\mathscr{P}$ for every nonidentity one-site Pauli monomial, so $\kappa=1-\eps$. Thus, for every $0<\eps\leq 1$, every strongly diffusive Clifford QCA thermalizes the depolarized state.

The choice of replacement state matters here. For example, the strongly diffusive QCA constructed by doubling in Eq. $(22)$ of Ref. \cite{kapustin2026chaosthermalization} preserves the all-zero product state. Indeed, the products of $Z$-operators are mapped to products of $Z$-operators, and resetting any subset of sites of this state to $|0\rangle^{\otimes 2}$ leaves it unchanged, so the state does not thermalize.

\section{Concluding remarks}

As discussed in Section 2, a family of Clifford QCAs obtained by reducing modulo $Q$ a single pseudo-unitary matrix recovers the corresponding classical many-body cat map in the limit  $Q\to\infty$. In the translationally invariant case, the ergodic properties of many-body cat maps  have been recently studied  \cite{kapustin2026thermalizationmanybodyclassicalfloquet}. In particular, Ref. \cite{kapustin2026thermalizationmanybodyclassicalfloquet} proves that aperiodic translationally-invariant many-body cat maps thermalize Gibbs states of all uniformly bounded and uniformly differentiable Hamiltonians. This result can be regarded as a classical analog of Corollary \ref{cor:kms-weight-thermalization}. However, in the classical case the proof relies not on the spatial spreading of observables, but on the spreading of information to smaller and smaller scales of the phase space, just like for Arnold's cat map. In the quantum case, the uncertainty principle imposes the minimum phase-space cell area of order $\hbar$, hence the loss of information can be caused only by unbounded spatial spreading of local observables. 

The results of Section 5 show that Hamiltonian dynamics restricted to discrete times cannot be strongly diffusive in the same sense as Floquet dynamics. Indeed, Hamiltonian dynamics has invariant states (KMS states at nonzero $\beta$), whereas Corollary \ref{cor:kms-weight-thermalization} would force even a nontracial KMS state to evolve to the tracial state. It would be very interesting to quantify operator spreading in quantum spin systems subject to chaotic Hamiltonian dynamics.

Finally, we note that the results of Sections 3 and 4 do not use pseudo-unitarity of $L$, therefore  the implication ${\textit{aperiodicity}}\implies {\textit{strong\ diffusivity}}$ applies to arbitrary elements of $\GL(D,\R_Q)$. Such elements describe classical invertible abelian Cellular Automata on $\Z^d$ with alphabet $(\Z/Q\Z)^D$ \cite{PV1}. Here ``abelian'' means that the update rule is an endomorphism of the abelian group of configurations. Together with invertibility, this means that the update rule is a group automorphism. Thus, we proved that an aperiodic invertible additive Cellular Automaton with alphabet $(\Z/Q\Z)^D$ is strongly diffusive. One can easily generalize this to invertible abelian Cellular Automata whose alphabet is an arbitrary finite abelian group. Note that invertibility is crucial to obtain strong diffusivity: in the non-invertible case, there are simple examples which are aperiodic and abelian but not strongly diffusive \cite{PV1}. However, one can show  that all aperiodic abelian Cellular Automata are weakly diffusive \cite{HRT2020}. However, for surjective abelian Cellular Automata in one dimension, aperiodicity still implies weak diffusivity \cite{HRT2020}

\section{Acknowledgments}

Proofs in this paper were obtained with the assistance of ChatGPT and Claude. ChatGPT was also used to edit the paper. All mathematical arguments were independently checked by the authors, who take full responsibility for the content of the paper. A.F. thanks Toyesh Jayaswal for helpful discussions. A.K. would like to thank l'Institut des Hautes \'{E}tudes Scientifiques for hospitality during the preparation of this work. A.K. was supported in part by the U.S.\ Department of Energy, Office of Science, Office of High Energy Physics, under Award Number DE-SC0011632, and by the Simons Investigator Award. A.F. was supported by the University of Southern California.

\clearpage

\printbibliography[title={References}]

\end{document}